\documentclass[11pt,a4paper]{article}
\usepackage[T1]{fontenc}
\usepackage[utf8]{inputenc}
\usepackage{lmodern,microtype}
\usepackage{geometry}
\usepackage{amsmath,amssymb,mathtools,amsthm,bm,mathrsfs}
\usepackage{booktabs,array,enumitem,graphicx,placeins}
\usepackage[hidelinks]{hyperref}
\hypersetup{pdftitle={Geometric Duality and Incremental Variational Principles for Thermodynamic Transport},pdfauthor={Mostafa Rostampour},pdfkeywords={contact geometry, geometrothermodynamics, thermodynamic transport, incremental variational principles, Schur complement}}
\graphicspath{{assets/}}
\setlist{nosep}

\newtheorem{theorem}{Theorem}[section]
\newtheorem{lemma}[theorem]{Lemma}
\newtheorem{proposition}[theorem]{Proposition}
\newtheorem{corollary}[theorem]{Corollary}

\theoremstyle{remark}
\newtheorem{remark}[theorem]{Remark}

\newcommand{\cL}{\mathcal L}
\newcommand{\cA}{\mathcal A}
\newcommand{\cK}{\mathcal K}
\newcommand{\cT}{\mathcal T}
\newcommand{\cC}{\mathcal C}
\newcommand{\cX}{\mathcal X}

\newcommand{\cM}{\mathcal M}
\newcommand{\dd}{\mathrm d}
\newcommand{\rank}{\operatorname{rank}}
\newcommand{\kerop}{\operatorname{ker}}
\newcommand{\Ran}{\operatorname{ran}}
\newcommand{\vol}{\mathrm{vol}}

\title{Geometric Duality and Incremental Variational Principles for Thermodynamic Transport}
\author{Mostafa Rostampour\thanks{ORCID: \href{https://orcid.org/0009-0000-1988-5660}{0009-0000-1988-5660}; E-mail: \href{mailto:Mostafarostampour@aut.ac.ir}{Mostafarostampour@aut.ac.ir}, \href{mailto:rostampourmostafa@gmail.com}{rostampourmostafa@gmail.com}}\\\small Department of Physics, Amirkabir University of Technology, Tehran, Iran}
\date{2 December 2026}

\begin{document}
	\maketitle
	
	\begin{abstract}
		We develop a local contact-geometric variational framework connecting scale-reduced thermodynamic Hessian geometry with incremental transport functionals. For a degree-one homogeneous generating potential, a strict contact shear maps the constitutive Legendrian graph to the zero section. In the sheared Darboux chart, the cotangent lift of radial scaling admits a regular zero-momentum contact reduction (a potential-shifted radial momentum in the original coordinates) identifying each fixed-scale slice with a reduced Legendrian submanifold. Whenever the reduced Hessian-derived metric is positive definite, the unique compatible completion adapted to the vertical Darboux polarization induces the inverse reduced metric on the complementary vertical Lagrangian. At a normalized frozen separable state, this vertical duality recasts the Tisza--Onsager functional of Magnenet and Schmittbuhl as an orthogonal-projection problem. In the separable ($C=0$) no-flux regime under uniform convexity, replacing the frozen equilibrium block by the Legendre-dual Bregman divergence yields a nonlinear implicit scheme with exact conservation, discrete entropy production, and geometric convergence to homogeneous equilibrium, verified on a one-dimensional cell-centred finite-volume benchmark. For nonseparable couplings ($C\ne0$), Schur-complement block inversion yields coercive $H^1$ variational problems and coupled Euler--Lagrange equations, tested on a synthetic two-channel benchmark by collocation and P1 finite elements under Dirichlet and pure natural Neumann conditions. The correspondence is local; material-specific constitutive identification and discrete entropy inequalities for coupled ($C\ne0$) or boundary-driven evolutions remain open.
	\end{abstract}
	
	{\small\tableofcontents}
	
	\section{Introduction}
	
	Thermodynamic geometry provides a geometric language for equilibrium state spaces and for relations among thermodynamic potentials. Its modern contact-geometric foundation goes back to Hermann and Mruga\l{}a, who formulated equilibrium states as Legendrian submanifolds of an odd-dimensional thermodynamic phase space carrying the Gibbs contact form \cite{Hermann1973,Mrugala1978}. In parallel, Weinhold and Ruppeiner endowed equilibrium state spaces with Riemannian Hessian metrics derived from the internal energy and entropy potentials, linking local thermodynamic stability and fluctuation theory to curvature and metric structure \cite{Weinhold1975,Ruppeiner1979,Ruppeiner1995}. Subsequent work lifted these Hessian structures to ambient bilinear forms on the contact phase space \cite{Mrugala1990}, and geometrothermodynamics (GTD) systematized the construction of ambient metrics whose pullbacks to Legendrian equilibrium manifolds encode local response and Legendre-transformation properties \cite{Quevedo2007,Quevedo2017}. Variational and metric-length questions have also appeared in this equilibrium setting: Salamon and Berry bounded finite-time dissipated availability in terms of Riemannian thermodynamic length along quasistatic paths \cite{SalamonBerry1983}, while V\'azquez, Quevedo, and S\'anchez formulated equilibrium hypersurfaces as extremal-volume configurations and discussed geodesics as quasistatic trajectories \cite{Vazquez2010}. Here we address a different question: whether a selected Quevedo Hessian tensor can supply the quadratic metric of an incremental variational formulation of continuum transport.
	
	Two geometric issues arise in passing from equilibrium Hessian metrics to incremental transport. First, thermodynamic potentials are often homogeneous of degree one in extensive variables, so their Hessians carry a radial null direction and the metric induced on the unreduced equilibrium manifold is generally degenerate. Fixing an extensive scale removes that direction in coordinates, yet the fixed-scale slice has one dimension fewer than a Legendrian submanifold of the original contact manifold. A genuine contact reduction is therefore required. General contact analogues of Marsden--Weinstein reduction were established by Albert and Willett \cite{Albert1989,Willett2002}, and geometric treatments of thermodynamic extensivity and Gibbs--Duhem scaling have been developed via homogeneous symplectic and Liouville lifts \cite{vanderSchaft2021}. Contact and symplectic reductions have also been used to derive thermodynamic contact structures from microscopic phase spaces; for example, Lim and Oh obtain thermodynamic contact geometry through a symplecto-contact reduction of statistical and kinetic phase spaces \cite{LimOh2023}. The reduction used here serves a more specific role: after a strict contact shear adapted to the generating potential, it quotients the cotangent lift of the extensive radial action in the sheared Darboux chart at its zero momentum level and identifies each regular fixed-scale constitutive section with a Legendrian submanifold of the reduced contact space. The corresponding momentum level is therefore potential-adapted rather than the unshifted radial momentum level in the original chart.
	
	A second issue concerns the metric away from the constitutive Legendrian. Although ambient contact metrics lifting equilibrium Hessian tensors have been studied from both statistical and contact-symmetry viewpoints \cite{Mrugala1990,Bravetti2015}, completing a prescribed positive metric on a Lagrangian subspace to a compatible metric on the surrounding symplectic contact distribution depends on the chosen reference compatible pair and transverse data, and is therefore noncanonical. This agrees with known obstructions to polarization-independent contact metrics: L\'opez-Monsalvo et al. show that, within the classes they analyze, Legendre-polarization invariance and the simultaneous induction of prescribed Hessian metrics on all Legendrian submanifolds cannot generally be imposed together \cite{LopezMonsalvo2021}. Accordingly, ``Quevedo-type'' refers below to the selected type-I tensor and its reduced pullback instead of a globally Legendre-invariant metric, and we work with a completion adapted to a chosen reduced Legendrian and scale section. Whereas the preliminary shear is only a potential-dependent change of contact coordinates, the scale reduction provides a genuine reduced contact setting in which the key geometric property is the exact inverse relation between the metric on the reduced Legendrian and that on its complementary vertical Lagrangian.
	
	Variational formulations of nonequilibrium thermodynamics likewise have a substantial history, beginning with Onsager's reciprocal relations and principle of least dissipation of energy \cite{Onsager1931I,Onsager1931II}. In modern continuum mechanics and mathematical physics, Gay-Balmaz and Yoshimura have developed Lagrangian formulations based on thermodynamic displacements and nonlinear nonholonomic constraints for discrete and continuum systems \cite{GayBalmaz2017I,GayBalmaz2017II}, while time-discrete incremental variational principles cast coupled dissipative updates as minimization problems over admissible increments in thermomechanical continua and gradient-extended dissipative solids \cite{YangStainierOrtiz2006,Miehe2011}. In a transport setting, Magnenet and Schmittbuhl (M\&S) formulate an incremental least-action principle using an absolute integral invariant (AII), obtain a quadratic functional combining positive Tisza stiffness \cite{Tisza1966} and Onsager transport blocks, and connect self-adjointness to symmetry of the constitutive matrices, with heat conduction as their main continuum example \cite{Magnenet2020}.
	
	Related geometric formalisms encode nonequilibrium thermodynamics through different structural data. GENERIC pairs a Poisson operator for reversible evolution with a symmetric dissipative operator generated by entropy, subject to degeneracy conditions enforcing energy conservation and entropy production \cite{GrmelaOttinger1997}; its relation to generalized gradient structures and thermoelastic dissipation has been analyzed in detail \cite{Mielke2011}, alongside mesoscopic contact-geometric realizations \cite{Grmela2014}. Port-Hamiltonian and Stokes--Dirac formulations emphasize power-preserving interconnection and boundary ports, with irreversible extensions incorporating entropy-producing constitutive relations and contact-geometric descriptions of thermodynamic processes \cite{EberardMaschke2004,EberardMaschkeVanDerSchaft2007,vanderSchaftMaschke2018}. Dirac formulations of irreversible thermodynamics encode reversible interconnection and irreversible constraints, including entropy production, on an enlarged state--covector space \cite{YoshimuraGayBalmaz2018}. In addition, extended irreversible thermodynamics enlarges the state space with flux-like or internal relaxation variables governed by a single generalized potential \cite{Jou2010}, a viewpoint that also connects with contact-geometric mesoscopic dynamics \cite{Grmela2014}. The construction developed below is complementary to these formalisms: it builds a positive compatible metric and an inverse-Hessian process map from a contact-reduced Hessian whose off-diagonal block comes from the mixed second derivatives of the extended generating potential, distinct from both Poisson/Dirac interconnection operators and Onsager cross coefficients.
	
	We examine how a selected equilibrium Hessian geometry generates the quadratic increment metric, how its complementary vertical metric yields the inverse constitutive blocks, and how the variational operator changes when equilibrium and transport variables are coupled by a nonzero mixed Hessian. Our analysis is organized around three linked results. First, we construct a local contact reduction for a degree-one homogeneous generating potential and show that a regular fixed-scale section represents a reduced Legendrian. Second, on any positive regular section, we obtain an adapted compatible metric whose restriction to the complementary vertical Lagrangian is exactly the inverse of the reduced Hessian metric. Third, this vertical duality yields an exact orthogonal-projection representation of the M\&S-type incremental functional, embeds its separable ($C=0$) no-flux specialization as the quadratic tangent approximation of a nonlinear Bregman scheme with discrete entropy production and geometric convergence, and extends to nonzero mixed Hessian blocks via a Schur-complement formula. Two numerical benchmarks test both regimes: a one-dimensional cell-centred finite-volume study verifies the nonlinear entropy-stable scheme in the separable case, and a homogeneous two-channel example tests the nonseparable coupled operator by comparing independent boundary-value collocation solutions with P1 finite-element refinements under both homogeneous Dirichlet and unconstrained pure natural Neumann boundary conditions.
	
	The role of the geometry can be stated explicitly: given an abstract positive-definite matrix $A_c$, both the compatible completion and the Hilbert-space projection can be constructed without contact geometry. The geometric contribution is the thermodynamic route producing those data from a degree-one homogeneous potential: a potential-adapted strict contact shear maps the constitutive graph to the zero section, contact reduction by the cotangent lift of radial scaling in that sheared chart quotients out the radial orbit so that each fixed-scale slice represents a reduced Legendrian, the reduced Hessian-derived metric specifies the geometry on that Legendrian, and the compatible completion fixes its inverse on the complementary vertical Lagrangian. In doing so, it removes the radial orbit while making each fixed-scale slice Legendrian (eliminating the equilibrium Euler degeneracy), distinguishes the exact $\alpha^2$-homothety under level rescaling from non-homothetic (and, for $X\ne0$, non-conformal) tilting of the scale hyperplane, and organizes nonseparable equilibrium--process couplings via the Schur complement into $H^1$-coercive problems with coupled Robin-type natural boundary conditions. Both the reduction and the completion depend on the chosen generating potential, scale section, and vertical polarization, and transport coefficients remain constitutive inputs. The result is thus a coordinated geometric--variational realization of these ingredients together with the Schur-coupled nonseparable extension, not a new general contact-reduction or abstract projection theorem.
	
	Note that the compatible vertical completion and projection theorems below rely only on the symmetry and positive definiteness of the reduced metric. Under the same hypotheses, they therefore apply to any positive-definite reduced Hessian metric, including sign-adjusted Weinhold- or Ruppeiner-type choices \cite{Weinhold1975,Ruppeiner1979} wherever positive on the selected section. The type-I Quevedo realization supplies a particular conformal representative with scalar prefactor $c(x)=\lambda\chi_E(x)$: at a frozen reference point normalized by $\lambda\chi_{E,0}=1$, the reduced metric coincides with the reduced Hessian itself, whereas spatial variation of $c(x)$ produces the weighted variable-coefficient extension analyzed in Sec.~\ref{sec:vertical}.
	
	\subsection{Scope and limitations}
	
	The results are local and conditional on the regularity, fixed-section, and positivity hypotheses introduced below. The contact structure supplies an exact closed two-form, whereas invariance of a process-level AII under a specified evolution field is a separate question that is not pursued here. Similarly, the nonseparable variational formulation is an analytic extension for any uniformly positive block field; interpreting its blocks as a thermodynamic Hessian requires the local integrability conditions of Sec.~\ref{sec:vertical}, and both numerical benchmarks are synthetic rather than calibrated to material data. Onsager reciprocity and constitutive closure remain physical inputs. While Sec.~\ref{subsec:nonlinear-entropy} establishes a discrete entropy-production inequality and geometric convergence for a Bregman-extended nonlinear scheme in the separable ($C=0$) no-flux regime under uniform convexity (validated numerically in Sec.~\ref{sec:C0_numerical_validation}), discrete entropy inequalities for nonseparable ($C\ne0$) or boundary-driven evolutions, as well as material-specific mixed Hessian blocks and positivity for measured media, remain outside the scope of this work.
	
	A direct continuation of the present projection-based construction is developed in a companion analysis \cite{RostampourConstrainedMixed}, which recasts the incremental Tisza--Onsager structure as a constrained mixed variational principle with independent Lagrange-multiplier blocks and Legendre-dual Fenchel--Young defects. Instead of eliminating the constitutive constraints geometrically, that formulation keeps the Tisza and Onsager residuals explicit and establishes an exact algebraic elimination of the auxiliary fields; establishing an explicit equivalence between the two constructions on a common benchmark remains an open direction.
	
	The paper is organized as follows. Sections~\ref{sec:contact}--\ref{sec:completion} develop the extended contact geometry, scale reduction, and compatible vertical completion. Section~\ref{sec:covector} establishes the covector-driven projection principle. Section~\ref{sec:vertical} proves the exact projection representation of the M\&S functional, derives its implicit balance law, treats nonseparable mixed Hessian blocks, and establishes a nonlinear entropy-stable Bregman extension in the separable no-flux regime. Sections~\ref{sec:idealgas} and~\ref{sec:C0_numerical_validation} present the analytical ideal-gas realization and the finite-volume numerical validation of the nonlinear separable scheme, respectively, while Sec.~\ref{sec:nonsep} tests the nonseparable two-channel operator numerically. Section~\ref{sec:discussion} summarizes the established results across both incremental regimes, outlines future directions, and concludes.
	
	\section{Extended contact geometry and the Quevedo pullback}
	\label{sec:contact}
	
	Let $q^A=(E^a,\psi^\mu)$ and $p_A=(I_a,X_\mu)$, with $a=1,\ldots,n$, $\mu=1,\ldots,s$, and $A=1,\ldots,N$ where $N=n+s$. We work in dimensionless Darboux coordinates obtained from reference scales satisfying $q_*^A p_{A*}=\phi_*$ (no sum on $A$). The contact manifold has dimension $2N+1$ and canonical contact one-form
	\begin{equation}
		\eta=\dd\phi-p_A\dd q^A
		=\dd\phi-I_a\dd E^a-X_\mu\dd\psi^\mu.
		\label{eq:eta}
	\end{equation}
	Given a smooth local generating potential $\Phi(E,\psi)$, its constitutive Legendrian embedding is
	\begin{equation}
		j_\Phi(q)=\bigl(\phi=\Phi(q),\,q,\,p=\nabla\Phi(q)\bigr),
		\qquad H_{AB}=\partial_A\partial_B\Phi,
		\label{eq:legendrian}
	\end{equation}
	with image $\cL_\Phi$, on which $j_\Phi^*\eta=0$. We partition the Hessian into equilibrium, mixed, and process blocks and denote the Euler contraction by $\chi_E$:
	\begin{equation}
		H=\begin{pmatrix}H_{EE}&H_{E\psi}\\H_{\psi E}&H_{\psi\psi}\end{pmatrix},
		\qquad \chi_E=E^a I_a,
		\label{eq:Hblocks}
	\end{equation}
	so that $\chi_E|_{\cL_\Phi}=E^a\Phi_{E^a}$. Neither $\psi=0$ nor $X=0$ is assumed.
	
	In the equilibrium sector, the selected Quevedo type-I metric takes the form
	\begin{equation}
		G_Q^I=\eta_E\otimes\eta_E+\chi_E\,\delta_a{}^b\,\dd E^a\odot\dd I_b,
		\qquad \eta_E=\dd\phi-I_a\dd E^a,
		\label{eq:Qmetric}
	\end{equation}
	where $\alpha\odot\beta=\tfrac12(\alpha\otimes\beta+\beta\otimes\alpha)$. Pulling $G_Q^I$ back to a fixed-$\psi_0$ equilibrium slice gives
	\begin{equation}
		g_{Q,ab}^I[\Phi(\cdot,\psi_0)]=\chi_E H_{ab}.
		\label{eq:qpull}
	\end{equation}
	Because $G_Q^I$ acts only on the equilibrium variables $(E^a,I_a)$, extending the metric to the cumulative-process directions requires additional structure. Below we adopt a graph-adapted Hessian extension in which the mixed block $H_{E\psi}$ and the process block $H_{\psi\psi}$ are supplied by the extended potential $\Phi$, while the overall scalar factor $\chi_E$ is retained from Eq.~\eqref{eq:qpull}. Throughout the paper, ``Quevedo-type'' refers specifically to this chosen type-I equilibrium pullback and its extended Hessian counterpart.
	
	\subsection{An ambient pseudo-Riemannian extension and its limitation}
	
	Pulling $H_{AB}(q)$ back from the base coordinates to a neighborhood of $\cL_\Phi$, define the constitutive conormal one-forms
	\begin{equation}
		\nu_A=\dd p_A-H_{AB}(q)\,\dd q^B.
		\label{eq:nu}
	\end{equation}
	The coframe $(\eta,\dd q^A,\nu_A)$ is everywhere invertible on this neighborhood, and both $\eta$ and $\nu_A$ vanish upon pullback to $\cL_\Phi$. Choose a nonsingular diagonal block $\Gamma=\operatorname{diag}(\gamma_E I_n,\gamma_T I_s)$ with $\gamma_E\gamma_T\ne0$, fix $\lambda\ne0$, and set
	\begin{equation}
		\boxed{
			G_{\rm new}^{\rm loc}=\eta\otimes\eta
			+\lambda\chi_E H_{AB}\,\dd q^A\otimes\dd q^B
			+2\Gamma_A{}^B\dd q^A\odot\nu_B.
		}
		\label{eq:Gnew}
	\end{equation}
	
	\begin{theorem}[Ambient regularity and exact selected pullback matching]\label{thm:ambient-pseudoriemannian}
		The graph-adapted tensor $G_{\rm new}^{\rm loc}$ is nondegenerate, with signature $(N+1,N)$, independently of $\rank H$ and of the value of $\chi_E$. In the coframe $(\eta,\dd q^A,\nu_A)$ its determinant equals $(-1)^N(\det\Gamma)^2$. Its pullback to $\cL_\Phi$ reproduces the extended Hessian tensor,
		\begin{equation}
			j_\Phi^*G_{\rm new}^{\rm loc}
			=\lambda\chi_EH_{AB}\,\dd q^A\otimes\dd q^B,
			\label{eq:fullpull}
		\end{equation}
		and on every fixed-$\psi_0$ equilibrium slice it reduces to the type-I Quevedo pullback,
		\begin{equation}
			j_{\Phi,\psi_0}^*G_{\rm new}^{\rm loc}
			=\lambda\chi_EH_{ab}\,\dd E^a\otimes\dd E^b
			=\lambda g_Q^I[\Phi(\cdot,\psi_0)],
			\label{eq:fixedpsipull}
		\end{equation}
		with $X_\mu=\Phi_{\psi^\mu}$ unconstrained.
	\end{theorem}
	
	\begin{proof}
		In the coframe $(\eta,\dd q,\nu)$, the metric matrix is
		\[
		\begin{pmatrix}1&0&0\\0&A&\Gamma\\0&\Gamma^T&0\end{pmatrix},
		\qquad A=\lambda\chi_EH=A^T.
		\]
		Since $\Gamma$ is invertible, the unimodular congruence $P=\left(\begin{smallmatrix}I_N&0\\-\frac12\Gamma^{-1}A&I_N\end{smallmatrix}\right)$ transforms the lower-right $2N\times2N$ block into $\left(\begin{smallmatrix}0&\Gamma\\\Gamma^T&0\end{smallmatrix}\right)$ (for any invertible $\Gamma$ and symmetric $A$), which has $N$ positive and $N$ negative eigenvalues and determinant $(-1)^N(\det\Gamma)^2$. Together with the $\eta\otimes\eta$ entry, this yields signature $(N+1,N)$ and the stated determinant. On $\cL_\Phi$, both $\eta$ and $\nu_A$ pull back to zero, leaving Eq.~\eqref{eq:fullpull}; setting $\dd\psi=0$ yields Eq.~\eqref{eq:fixedpsipull}.
	\end{proof}
	
	\begin{remark}
		Although $G_{\rm new}^{\rm loc}$ achieves exact pullback matching on $\cL_\Phi$, its split signature $(N+1,N)$ prevents it from inducing a positive-definite compatible metric on the contact distribution or a positive inverse on the vertical Lagrangian; nondegeneracy is maintained solely by the indefinite tangent--conormal pairing $\Gamma$. Thus, lifting a degenerate homogeneous Hessian directly to a nondegenerate ambient contact metric without quotienting the radial scaling orbit forces an indefinite signature. Obtaining a positive vertical dual therefore motivates the two-step passage developed below: removing the radial degeneracy by contact reduction in Sec.~\ref{sec:reduction}, followed by the separate symplectic compatible completion on the reduced space in Sec.~\ref{sec:completion}.
	\end{remark}
	
	\section{Homogeneity and the contact reduction of the scale direction}
	\label{sec:reduction}
	
	Assume now that the generating potential is homogeneous of degree one in the extensive variables at fixed $\psi$:
	\begin{equation}
		\Phi(tE,\psi)=t\Phi(E,\psi),\qquad t>0.
		\label{eq:homog}
	\end{equation}
	Here $\psi^\mu$ denote scale-invariant (specific) cumulative-flow coordinates; if total extensive flows $\Psi^\mu$ are given instead, one passes to $\psi^\mu=\Psi^\mu/r$ prior to reduction. Differentiating Euler's identity yields
	\begin{equation}
		E^a\Phi_{E^a}=\Phi,\qquad H_{EE}E=0,
		\qquad E^aH_{a\mu}=\Phi_{\psi^\mu}=X_\mu.
		\label{eq:Eulerblocks}
	\end{equation}
	Hence the radial direction lies in $\ker H_{EE}$, whereas on the full extended Hessian
	\begin{equation}
		H\binom{E}{0}=\binom{0}{X},
		\label{eq:fullradial}
	\end{equation}
	so the radial vector ceases to be null for $H$ whenever $X\ne0$.
	
	Fix a nonzero linear functional $\ell(E)$ and restrict to the open half-space (or cone) where $r:=\ell(E)>0$. Writing the unit-scale hyperplane as $\mathcal E_1:=\{\bar E:\ell(\bar E)=1\}$, we parametrize $E=r\bar E(y)$ in local coordinates $y=(y^1,\ldots,y^{n-1})$ on $\mathcal E_1$. The extensive scaling flow at fixed $\psi$ is generated by
	\begin{equation}
		Z=E^a\frac{\partial}{\partial E^a}=r\frac{\partial}{\partial r},
		\label{eq:radialZ}
	\end{equation}
	and the fixed-scale constitutive slice is $\Sigma_c:=\{r=c\}\cap\cL_\Phi$, retaining all admissible $\psi$ directions.
	
	\subsection{Strict contact shear}
	
	The first-jet translation
	\begin{equation}
		\widetilde\phi=\phi-\Phi(q),\qquad
		\pi_A=p_A-\Phi_{q^A}(q)
		\label{eq:shear}
	\end{equation}
	is a strict contactomorphism, since
	\begin{equation}
		\dd\widetilde\phi-\pi_A\dd q^A=\dd\phi-p_A\dd q^A=\eta,
		\label{eq:strictshear}
	\end{equation}
	and maps the constitutive Legendrian $\cL_\Phi$ onto the zero section
	\begin{equation}
		\widetilde\cL_0=\{\widetilde\phi=0,\ \pi_A=0\}.
		\label{eq:zeroset}
	\end{equation}
	Passing on the base to $(r,y^\alpha,\psi^\mu)$ induces the conjugate momenta $\pi_r=\pi_a\bar E^a(y)$, $\pi_\alpha=r\pi_a\partial_{y^\alpha}\bar E^a(y)$, and $\Pi_\mu=\pi_{n+\mu}$, in which the contact form reads
	\begin{equation}
		\eta=\dd\widetilde\phi-\pi_r\dd r-\pi_\alpha\dd y^\alpha-\Pi_\mu\dd\psi^\mu.
		\label{eq:adaptedeta}
	\end{equation}
	
	\subsection{Contact reduction theorem}
	
	The strict shear~\eqref{eq:shear} merely flattens $\cL_\Phi$ to the zero section in a potential-dependent Darboux chart. In these sheared coordinates $(r,y,\psi;\widetilde\phi,\pi_r,\pi_\alpha,\Pi_\mu)$, consider the cotangent lift of radial scaling $r\mapsto e^s r$ at fixed $(y,\psi,\widetilde\phi)$, under which $\pi_r\mapsto e^{-s}\pi_r$ while $\pi_\alpha$ and $\Pi_\mu$ remain invariant (equivalently, $\pi_a\mapsto e^{-s}\pi_a$ in the $E$-chart). Define the associated radial momentum and its zero level set by
	\begin{equation}
		\mu:=\pi(Z)=r\pi_r,\qquad \cC:=\mu^{-1}(0)=\{\pi_r=0\}.
		\label{eq:moment}
	\end{equation}
	
	\begin{remark}[Potential dependence and Euler interpretation of $\mu=0$]
		Let $p_r^{\rm old}=I_a\bar E^a(y)$ denote the radial momentum prior to the shear~\eqref{eq:shear}, so that $\pi_r=p_r^{\rm old}-\partial_r\Phi$. Because homogeneity~\eqref{eq:homog} reads $\Phi(r,y,\psi)=r\,\overline\Phi(y,\psi)$, Euler's identity gives $r\partial_r\Phi=\Phi$, and hence
		\begin{equation}
			\mu=r\pi_r=rp_r^{\rm old}-\Phi=E^aI_a-\Phi(E,\psi).
			\label{eq:shiftedscalemomentum}
		\end{equation}
		In the original unsheared coordinates, the level set $\cC=\{\mu=0\}$ is therefore the shifted hypersurface $E^aI_a=\Phi(E,\psi)$, which reduces on $\cL_\Phi$ to Euler's relation $\chi_E=\Phi$. By contrast, the potential-independent Euler hypersurface in the ambient contact space is $E^aI_a=\phi$; the two hypersurfaces agree precisely on the slice $\widetilde\phi=0$ (and in particular on $\cL_\Phi$). Conjugating the radial lift back by the inverse shear yields the corresponding potential-adapted characteristic flow in the original chart.
	\end{remark}
	
	In the sheared Darboux chart, the infinitesimal generator of the radial cotangent lift is
	\begin{equation}
		\cX_Z=r\frac{\partial}{\partial r}-\pi_r\frac{\partial}{\partial\pi_r},
		\qquad \cX_Z(\widetilde\phi)=0,
		\label{eq:liftZ}
	\end{equation}
	with all remaining coordinates $(y,\psi,\pi_\alpha,\Pi_\mu)$ held fixed.
	
	\begin{theorem}[Potential-adapted scale contact reduction]\label{thm:scale-reduction}
		On the cone $r>0$, the hypersurface $\cC=\{\pi_r=0\}$ is regular and invariant under $\cX_Z$. Let $\xi=\ker\eta$ and $\xi_{\cC}=T\cC\cap\xi$. Then $\cX_Z$ preserves $\eta$, is tangent to $\widetilde\cL_0$, and spans the characteristic line $\ker(\dd\eta|_{\xi_{\cC}})$ (while $\ker(\dd\eta|_{T\cC})$ additionally contains the Reeb vector field $\partial_{\widetilde\phi}$). The quotient
		\begin{equation}
			\overline{\cM}:=\cC/\mathbb R_{\cX_Z}
			\label{eq:reducedM}
		\end{equation}
		is locally a contact manifold of dimension $2N-1$ with contact form
		\begin{equation}
			\overline\eta=\dd\widetilde\phi-\pi_\alpha\dd y^\alpha-\Pi_\mu\dd\psi^\mu.
			\label{eq:reducedeta}
		\end{equation}
		The reduced constitutive image $\overline\cL_\Phi:=\widetilde\cL_0/\mathbb R_{\cX_Z}$ is a Legendrian submanifold of dimension $N-1$, and every fixed-scale slice $r=c$ identifies $\Sigma_c$ with $\overline\cL_\Phi$.
	\end{theorem}
	
	\begin{proof}
		On $r>0$, $\dd\mu=r\dd\pi_r+\pi_r\dd r$ is nowhere vanishing along $\cC$, so $\cC$ is a regular hypersurface. Writing $\omega=\dd\eta=\dd r\wedge\dd\pi_r+\dd y^\alpha\wedge\dd\pi_\alpha+\dd\psi^\mu\wedge\dd\Pi_\mu$, direct contraction gives
		\begin{equation}
			\iota_{\cX_Z}\omega=\dd\mu,
			\qquad \eta(\cX_Z)=-\mu,
			\qquad \mathcal L_{\cX_Z}\eta=0.
			\label{eq:contractionscale}
		\end{equation}
		In particular, $\cX_Z$ is the contact Hamiltonian vector field generated by $\mu$ (under the convention $\eta(X_H)=-H$ and $\iota_{X_H}\dd\eta=\dd H-R(H)\eta$, with Reeb vector field $R=\partial_{\widetilde\phi}$), and it is strict because $R(\mu)=\partial_{\widetilde\phi}\mu=0$. Along $\cC$, we have $\mu=0$, so $\cX_Z$ is tangent to $\cC$ and lies in $\xi_{\cC}$. For any $v\in\xi_{\cC}$, $\omega(\cX_Z,v)=\dd\mu(v)=0$. Since $\xi_{\cC}$ is a hyperplane in the symplectic fibre $(\xi,\omega|_\xi)$, the kernel of $\omega|_{\xi_{\cC}}$ is one-dimensional and therefore equals $\operatorname{span}\{\cX_Z\}$. Because $\eta|_{\cC}$ is $\cX_Z$-invariant and horizontal along $\cX_Z$, it descends to $\overline{\cM}$. Setting $\pi_r=0$ and quotienting by $r\mapsto e^s r$ eliminates the radial pair $(r,\pi_r)$ and yields Eq.~\eqref{eq:reducedeta}, the canonical contact form on the contactization of $T^*(\mathcal E_1\times\mathcal P)$, where $\mathcal P$ denotes the coordinate domain of the specific cumulative flows $\psi$. Finally, $\widetilde\cL_0\subset\cC$ is $\cX_Z$-invariant, and its quotient $\{\widetilde\phi=0,\pi_\alpha=0,\Pi_\mu=0\}$ is an $(N-1)$-dimensional Legendrian submanifold diffeomorphic to each slice $\Sigma_c$.
	\end{proof}
	
	\begin{remark}[Section dependence and scaling of the reduced metric]
		While the contact quotient $\overline{\cM}$ is fixed once the sheared radial action is chosen, the pullback metric $g:=j_\Phi^*G_{\rm new}^{\rm loc}$ in Eq.~\eqref{eq:fullpull} is not basic with respect to the scale fibration. First, by Eq.~\eqref{eq:Eulerblocks}, any tangent vector $v=(\delta E,\delta\psi)\in T\cL_\Phi$ satisfies
		\begin{equation}
			g(Z,v)=\lambda\chi_E X_\mu\,\delta\psi^\mu,
			\label{eq:radialpairmetric}
		\end{equation}
		so horizontality ($g(Z,\cdot)=0$) fails whenever transport directions with $X\ne0$ are active. Second, degree-one homogeneity at fixed $\lambda$ implies that the radial flow $\varphi_s(E,\psi)=(e^sE,\psi)$ pulls $g$ back as $\varphi_s^*g=e^{2s}g$, and hence $\mathcal L_Zg=2g\ne0$; thus $g$ itself is homothetic rather than $Z$-invariant. On a fixed-$\psi$ slice (where $\delta\psi=0$ and $g$ is horizontal), the conformal rescaling $\chi_E^{-2}g$ (for $\chi_E\ne0$) is both horizontal and $Z$-invariant and therefore basic; conversely, when transport variations with $X\ne0$ are retained, no nonvanishing scalar rescaling restores horizontality. We therefore transport the restriction of $g$ along a chosen scale section $r=c$, which serves as a horizontal complement to the scale orbit and introduces a residual dependence on that section. Here $H_{AB}$ always denotes the Hessian in the original affine extensive coordinates, pulled back by the section inclusion instead of differentiated directly in a nonlinear shape chart $y$.
		
		Two kinds of section changes behave differently. First, holding $\lambda$, the linear functional $\ell$, and the shape coordinates $\bar E(y)$ fixed while rescaling the level from $r=c$ to $r=\alpha c$ ($\alpha>0$) produces a pure homothety: at fixed $\psi$, homogeneity implies that $\chi_E$ scales as $\alpha$, while $H_{EE}$, $H_{E\psi}$, and $H_{\psi\psi}$ scale as $\alpha^{-1}$, $1$, and $\alpha$, respectively. Because tangent displacements along $E$ scale by $\alpha$ while those along $\psi$ are unchanged, all three blocks of the pulled-back section metric acquire the same factor:
		\begin{equation*}
			\overline g_{\alpha c}=\alpha^2\overline g_c,
			\qquad A_{\alpha c}=\alpha^2A_c,
			\qquad A_{\alpha c}^{-1}=\alpha^{-2}A_c^{-1}.
		\end{equation*}
		Consequently, at fixed drive the minimizer of the vertical quadratic functional in Sec.~\ref{sec:vertical} scales by $\alpha^2$, whereas rescaling the drive by $\alpha^{-2}$ multiplies the entire functional by $\alpha^{-2}$ and leaves the minimizer invariant. Second, replacing $\ell$ by a non-proportional linear functional $\tilde\ell$ (positive on the patch under consideration) tilts the unit section to $\tilde E(y)=\rho(y)\bar E(y)$ with the nonconstant positive factor $\rho(y):=1/\tilde\ell(\bar E(y))$. Writing $E=\rho(y)E_{\rm old}$ with $E_{\rm old}=c\bar E(y)$, we have $\dd E=\rho\,\dd E_{\rm old}+(\dd\ln\rho)E$. Using degree-one homogeneity together with $H_{EE}E=0$ and $E^aH_{a\mu}=X_\mu$ (Eqs.~\eqref{eq:Eulerblocks} and~\eqref{eq:radialpairmetric}), the induced section metric becomes
		\begin{equation*}
			\overline g_{\tilde\ell,c}
			=\rho(y)^2\Bigl(\overline g_{\ell,c}
			+2\lambda\chi_E^{\rm old}\,\dd(\ln\rho)\odot(X_\mu^{\rm old}\,\dd\psi^\mu)\Bigr),
		\end{equation*}
		where $\chi_E^{\rm old}$ and $X_\mu^{\rm old}$ are evaluated along $E_{\rm old}=c\bar E(y)$. Thus tilting $\ell$ already multiplies the induced tensor by the nonconstant conformal factor $\rho(y)^2$ when $X=0$, and when $X\ne0$ it additionally shifts the mixed $(y,\psi)$ block, breaking conformal equivalence altogether.
	\end{remark}
	
	\subsection{Positivity on a fixed-scale section}
	
	Through the identification $\Sigma_c\simeq\overline\cL_\Phi$ of Theorem~\ref{thm:scale-reduction}, we define the reduced section metric on $\overline\cL_\Phi$ by
	\begin{equation}
		\overline g_c:=\left.\lambda\chi_EH_{AB}\,\dd q^A\otimes\dd q^B\right|_{T\Sigma_c}.
		\label{eq:gc}
	\end{equation}
	By Eq.~\eqref{eq:Eulerblocks}, $\chi_E=\Phi$ everywhere on $\cL_\Phi$. On a fixed-$\psi$ slice only the equilibrium block $\lambda\Phi H_{EE}$ enters; under the nondegeneracy condition
	\begin{equation}
		\rank H_{EE}=n-1,\qquad \ker H_{EE}=\operatorname{span}\{E\},
		\label{eq:rankEE}
	\end{equation}
	restricting to a transverse hyperplane $\ell(E)=c$ removes the radial null space, and $\overline g_c$ is positive definite whenever the sign of $\lambda\Phi H_{EE}$ is positive on $T\Sigma_c$. For a strictly concave entropy potential $\Phi=S>0$, this selects $\lambda<0$.
	
	When variations in $\psi$ are also included, condition~\eqref{eq:rankEE} must be supplemented by positivity of the full restricted block $\lambda\chi_EH|_{T\Sigma_c}$, which involves both $H_{E\psi}$ and $H_{\psi\psi}$ and is formulated via the Schur complement in Sec.~\ref{sec:vertical}.
	
	\section{Compatible completion and the exact vertical dual}
	\label{sec:completion}
	
	The scale-reduced contact distribution $\overline\xi=\ker\overline\eta$ is a symplectic vector bundle with symplectic form $\overline\omega=\dd\overline\eta$, and the tangent bundle $T\overline\cL_\Phi$ of the reduced Legendrian is a Lagrangian subbundle of $\overline\xi|_{\overline\cL_\Phi}$. In the reduced Darboux coordinates $(y^\alpha,\psi^\mu;\widetilde\phi,\pi_\alpha,\Pi_\mu)$ of Eq.~\eqref{eq:reducedeta}, $\overline\cL_\Phi$ sits at the zero section $\{\widetilde\phi=0,\ \pi_\alpha=0,\ \Pi_\mu=0\}$ and admits the complementary vertical Lagrangian subbundle $\overline{\mathcal V}:=\operatorname{span}\{\partial/\partial\pi_\alpha,\ \partial/\partial\Pi_\mu\}\subset\overline\xi|_{\overline\cL_\Phi}$. Below we refer to sections of $\overline\xi$ as contact-distribution vectors and to sections of $T\overline\cL_\Phi$ as Legendrian-tangent (or base-tangent) vectors. In this Darboux chart, the standard $\overline\omega$-compatible pair $(h_0,J_0)$ satisfies $J_0(T\overline\cL_\Phi)=\overline{\mathcal V}$.
	
	\begin{lemma}[Compatible extension with prescribed Lagrangian metric]
		Let $(V,\omega)$ be a finite-dimensional symplectic vector space, $L\subset V$ a Lagrangian subspace, and $(h_0,J_0)$ an $\omega$-compatible positive pair with complementary vertical Lagrangian $\mathcal V:=J_0L$. Choose a basis of $L$ that is orthonormal for $h_0|_L$, and equip $\mathcal V$ with its $J_0$-image basis. For every symmetric positive-definite matrix $A$ on $L$, there is a unique $\omega$-compatible complex structure $J_A$ satisfying $J_AL=\mathcal V$ and $h_A|_L=A$, where $h_A:=\omega(\cdot,J_A\cdot)$. In the adapted basis of $L\oplus\mathcal V$,
		\begin{equation}
			J_A=\begin{pmatrix}0&-A^{-1}\\A&0\end{pmatrix},
			\qquad h_A=\omega(\cdot,J_A\cdot)=\begin{pmatrix}A&0\\0&A^{-1}\end{pmatrix}.
			\label{eq:JAmatrix}
		\end{equation}
		In particular, $h_A|_L=A$, $h_A|_{\mathcal V}=A^{-1}$, and $L\perp_{h_A}\mathcal V$.
	\end{lemma}
	
	\begin{proof}
		Because $L$ is Lagrangian and $J_0$ is $\omega$-compatible, the chosen basis of $L\oplus\mathcal V$ is a Darboux basis in which $\omega$ has matrix $\Omega=\left(\begin{smallmatrix}0&I\\-I&0\end{smallmatrix}\right)$. Any complex structure $J$ satisfying $JL=\mathcal V$ (and hence $J\mathcal V=J^2L=L$) has off-diagonal block form $J=\left(\begin{smallmatrix}0&B\\C&0\end{smallmatrix}\right)$, giving $\Omega J=\operatorname{diag}(C,-B)$. Matching $h|_L=A$ fixes $C=A$, and $J^2=-I$ then forces $B=-A^{-1}$. Direct multiplication confirms $J_A^2=-I$, $J_A^T\Omega J_A=\Omega$ (by $A^T=A$), and $\Omega J_A=\operatorname{diag}(A,A^{-1})>0$.
	\end{proof}
	
	\begin{theorem}[Scale-reduced Quevedo completion and vertical duality]\label{thm:vertical-duality}
		Assume that the section metric $\overline g_c$ in Eq.~\eqref{eq:gc} is smooth and positive definite, and let $A_c$ denote its matrix on $T\overline\cL_\Phi$ in the reduced Darboux chart~\eqref{eq:reducedeta}. Then there exists a unique smooth $\overline\omega$-compatible pair $(\overline h_c,J_{A_c})$ on $\overline\xi|_{\overline\cL_\Phi}$ with $J_{A_c}(T\overline\cL_\Phi)=\overline{\mathcal V}$ such that
		\begin{equation}
			\boxed{\overline h_c|_{T\overline\cL_\Phi}=\overline g_c,
				\qquad \overline h_c|_{\overline{\mathcal V}}=A_c^{-1}.}
			\label{eq:verticaldual}
		\end{equation}
		Under the symplectic identification $\overline{\mathcal V}\cong T^*\overline\cL_\Phi$ induced by $\overline\omega$, the vertical restriction $\overline h_c|_{\overline{\mathcal V}}$ is the dual metric of $\overline g_c$; this completion depends on the chosen scale section and vertical polarization $\overline{\mathcal V}$.
	\end{theorem}
	
	\begin{proof}
		After the strict shear~\eqref{eq:shear} and the scale reduction of Theorem~\ref{thm:scale-reduction}, $\overline\cL_\Phi$ is the zero section and $T\overline\cL_\Phi\oplus\overline{\mathcal V}$ is a Lagrangian splitting of $\overline\xi|_{\overline\cL_\Phi}$ adapted to the standard compatible pair $(h_0,J_0)$. Applying the preceding lemma fibrewise with $A=A_c$ yields $(\overline h_c,J_{A_c})$ uniquely with Eq.~\eqref{eq:verticaldual}; smoothness follows from smoothness of $A_c$ and of matrix inversion on the symmetric positive-definite cone. Finally, in the reduced Darboux frame, $\overline\omega$ pairs the vertical basis directly with the dual of the base-tangent basis, identifying $A_c^{-1}$ with the induced dual metric on $T^*\overline\cL_\Phi$.
	\end{proof}
	
	\begin{remark}[Relation to the unreduced shear]
		Before scale reduction, the tangent space to the constitutive graph $\cL_\Phi$ is $L_H=\{(v,Hv)\}$. The symplectic shear
		\begin{equation}
			S_H=\begin{pmatrix}I&0\\-H&I\end{pmatrix},\qquad
			S_H^T\Omega S_H=\Omega,
			\label{eq:shearH}
		\end{equation}
		maps $L_H$ onto the horizontal Lagrangian, so $(h_0',J_0')=(S_H^*h_0,S_H^{-1}J_0S_H)$ is an $\omega$-compatible reference pair adapted to $L_H$. Whenever the unreduced Hessian metric $A=\lambda\chi_E H$ is positive definite, the lemma applies directly in this sheared frame. For a degree-one homogeneous potential, however, the unreduced equilibrium Hessian has a nontrivial radial kernel, so the scale reduction of Sec.~\ref{sec:reduction} must precede inversion.
	\end{remark}
	
	\section{Covector-driven variational principle}
	\label{sec:covector}
	
	Let $\Omega_x$ be a bounded spatial domain with volume measure $\dd V$, let $z:\Omega_x\to\overline\cL_\Phi$ be a frozen reference state map, and let $E_\Sigma=z^*T\overline\cL_\Phi$ be the pullback tangent bundle, equipped with a fixed reference fibre norm $|\cdot|$. Assume that $\overline g_c$ is measurable and uniformly equivalent to this reference metric along $z$. Let $\mathscr U_{\rm ad}$ be a Hilbert space of admissible increments and let
	\begin{equation}
		\cK:\mathscr U_{\rm ad}\longrightarrow L^2(\Omega_x,E_\Sigma)
		\label{eq:Kmap}
	\end{equation}
	be a bounded linear process operator. For almost every $x\in\Omega_x$, let $Y(x)\in\overline\xi_{z(x)}$ be a contact-distribution vector along $z(x)$, and define the associated driving covector and its Riesz representative by
	\begin{equation}
		f_x(v):=\overline\omega_{z(x)}(v,Y(x)),\qquad
		v\in(E_\Sigma)_x,
		\qquad
		F(x):=(\overline g_{c,x}^{\flat})^{-1}f_x.
		\label{eq:covdrive}
	\end{equation}
	Because $T_{z(x)}\overline\cL_\Phi$ is Lagrangian in $\overline\xi_{z(x)}$, the covector $f_x$ depends only on $Y(x)$ modulo $T_{z(x)}\overline\cL_\Phi$. Assuming $f\in L^2(\Omega_x,E_\Sigma^*)$, we have $F\in L^2(\Omega_x,E_\Sigma)$, and we define the quadratic action
	\begin{equation}
		\boxed{
			\cA[u;f]=\frac12\int_{\Omega_x}\overline g_c(\cK u,\cK u)\,\dd V
			-\int_{\Omega_x}f_x\bigl((\cK u)(x)\bigr)\,\dd V.
		}
		\label{eq:reducedaction}
	\end{equation}
	By construction, $\cA[u;f]$ depends solely on $\overline g_c$ and $f$; the compatible metric $\overline h_c$ enters only when interpreting the dual sector geometrically in Sec.~\ref{sec:vertical}.
	
	\begin{proposition}[Projection theorem for the covector-driven action]
		Assume that $\overline g_c$ is uniformly equivalent to the reference fibre metric on $E_\Sigma$ and that $f\in L^2(\Omega_x,E_\Sigma^*)$. Equip $\mathscr H_g:=L^2(\Omega_x,E_\Sigma)$ with the inner product $\langle v,w\rangle_g:=\int_{\Omega_x}\overline g_{c,x}(v(x),w(x))\,\dd V$ and induced norm $\|\cdot\|_g$. If $\Ran\cK$ is closed in $\mathscr H_g$ and $P:\mathscr H_g\to\Ran\cK$ denotes the $\overline g_c$-orthogonal projection, then $\cA[\cdot;f]$ attains its minimum over $\mathscr U_{\rm ad}$, with
		\begin{equation}
			\boxed{\cK u_*=PF,\qquad
				\min_{u\in\mathscr U_{\rm ad}}\cA[u;f]=-\frac12\|PF\|_g^2.}
			\label{eq:projection}
		\end{equation}
		The image $\cK u_*$ is unique; the minimizer $u_*$ is unique modulo $\kerop\cK$, and unique outright when $\cK$ is injective. Moreover, $u_*$ satisfies the weak Euler--Lagrange equation
		\begin{equation}
			\cK^*(\overline g_c^{\flat}\cK u_*-f)=0,
			\label{eq:weakred}
		\end{equation}
		where $\cK^*:L^2(\Omega_x,E_\Sigma^*)\to\mathscr U_{\rm ad}^*$ denotes the Banach dual (transpose) of $\cK$.
	\end{proposition}
	
	\begin{proof}
		Using $F=(\overline g_c^{\flat})^{-1}f$, completing the square in $\mathscr H_g$ gives
		\begin{align}
			\cA[u;f]
			&=\frac12\|\cK u\|_g^2-\langle F,\cK u\rangle_g\\
			&=\frac12\|\cK u-F\|_g^2-\frac12\|F\|_g^2.
			\label{eq:squarecov}
		\end{align}
		Minimizing $\cA[u;f]$ is therefore equivalent to finding the nearest point to $F$ in the closed subspace $\Ran\cK$. By the Hilbert projection theorem, this nearest point is uniquely $\cK u_*=PF$, so preimages $u_*$ exist and differ by elements of $\kerop\cK$. Substituting $\cK u_*=PF$ into Eq.~\eqref{eq:squarecov} and applying the Pythagorean identity $\|PF-F\|_g^2=\|F\|_g^2-\|PF\|_g^2$ yields the minimum value in Eq.~\eqref{eq:projection}. Finally, orthogonality in $\mathscr H_g$, namely $\langle\cK u_*-F,\cK v\rangle_g=\int_{\Omega_x}(\overline g_c^{\flat}\cK u_*-f)_x\bigl((\cK v)(x)\bigr)\,\dd V=0$ for every $v\in\mathscr U_{\rm ad}$, is precisely Eq.~\eqref{eq:weakred}.
	\end{proof}
	
	\begin{corollary}[A sufficient coercivity condition]
		Suppose there exist constants $0<c_0\le C_0$ and $\kappa>0$ such that $c_0|v|^2\le\overline g_c(v,v)\le C_0|v|^2$ fibrewise and $\|\cK u\|_{L^2}\ge\kappa\|u\|_{\mathscr U_{\rm ad}}$ for all $u\in\mathscr U_{\rm ad}$. Then $\cK$ is injective with closed range, and the symmetric bilinear form $a(u,v):=\langle\cK u,\cK v\rangle_g$ is continuous with constant $C_0\|\cK\|^2$ (where $\|\cK\|$ is the operator norm from $\mathscr U_{\rm ad}$ to $L^2(\Omega_x,E_\Sigma)$ equipped with the reference $L^2$ norm induced by $|\cdot|$) and coercive with constant $\alpha=c_0\kappa^2$. In particular, Lax--Milgram guarantees a unique minimizer $u_*\in\mathscr U_{\rm ad}$.
	\end{corollary}
	
	\begin{remark}
		At any minimizer, orthogonality yields the work--cost balance $\|\cK u_*\|_g^2=\langle F,\cK u_*\rangle_g=\int_{\Omega_x}f_x\bigl((\cK u_*)(x)\bigr)\,\dd V\ge0$. Interpreting this nonnegative quantity as physical entropy production requires an additional constitutive identification of the drive $f$ with a thermodynamic entropy-production pairing.
	\end{remark}
	
	As a nonlinear path-space counterpart to the frozen-state functional~\eqref{eq:reducedaction}, evaluating $\overline g_c$ along a smooth curve $\gamma:[t_0,t_1]\to\overline\cL_\Phi$ itself (with $\dot\gamma$ in place of $\cK u$ and $f=0$) yields the reduced energy functional
	\begin{equation}
		\cA_{\rm path}[\gamma]=\frac12\int_{t_0}^{t_1}\overline g_{c,\gamma(t)}(\dot\gamma(t),\dot\gamma(t))\,\dd t,
		\label{eq:geodesicenergy}
	\end{equation}
	whose fixed-endpoint critical curves are affinely parametrized geodesics of $(\overline\cL_\Phi,\overline g_c)$. Because the metric depends on $\gamma(t)$ instead of a fixed reference state $z$, Eq.~\eqref{eq:geodesicenergy} lies outside the linear Hilbert-space projection framework above and describes geodesics constrained to $\overline\cL_\Phi$ rather than free trajectories of an ambient metric.
	
	\section{Vertical duality and the M\&S incremental principle}
	\label{sec:vertical}
	
	\subsection{Exact block realization}
	
	Let $m:=n-1$ be the dimension of the scale-reduced equilibrium manifold, and replace the general local chart $y^\alpha$ of Sec.~\ref{sec:reduction} by affine coordinates $e^a$ ($a=1,\ldots,m$) on the fixed-scale hyperplane $r=r_0$ (while retaining the subscript $c$ on $A_c$ and $\overline h_c$ from Sec.~\ref{sec:completion}). Denote the scale-invariant cumulative-flow coordinates by $\psi^{ai}$, where $i=1,\ldots,d$ labels Cartesian spatial directions. Thus $s=md$, and the reduced Legendrian has dimension $m+s=(n-1)+s=N-1$, matching Theorem~\ref{thm:scale-reduction}. Throughout this subsection we assume $\Delta t>0$ and take $T_{\rm red}=T_{\rm red}^T>0$ and $L=L^T>0$. At a frozen reference state, suppose the reduced Hessian-derived metric takes the separable block form
	\begin{equation}
		A_c=\lambda\chi_{E,0}H_{\rm red}
		=\begin{pmatrix}
			T_{\rm red}&0\\[1mm]
			0&(\Delta t L)^{-1}\otimes I_d
		\end{pmatrix},
		\qquad T_{\rm red}=T_{\rm red}^T>0,\quad L=L^T>0,
		\label{eq:MSmatch}
	\end{equation}
	where $T_{\rm red}$ is the equilibrium Hessian restricted to the fixed-scale tangent space and $(\Delta t L)^{-1}\otimes I_d$ is the spatially isotropic transport block. Under the frozen normalization $\lambda\chi_{E,0}=1$, $A_c$ coincides with the reduced Hessian $H_{\rm red}$ of the extended potential introduced in Sec.~\ref{sec:contact}. By Theorem~\ref{thm:vertical-duality}, the vertical duality below relies only on the symmetry and positive definiteness of $A_c$; the type-I Quevedo representative enters specifically through the conformal prefactor $c(x):=\lambda\chi_E(x)$.
	
	To realize Eq.~\eqref{eq:MSmatch} from a degree-one homogeneous potential, start on the fixed-scale section $r=r_0$ with the separable reduced potential
	\begin{equation}
		\overline\Phi_{\rm fr}(e,\psi)=\Phi_{\rm eq}(e)
		+\frac12\psi^{ai}\bigl[(\Delta t L)^{-1}\bigr]_{ab}\psi^{bi},
		\qquad D^2_e\Phi_{\rm eq}(e_0)=T_{\rm red},
		\label{eq:frpotential}
	\end{equation}
	with Euclidean summation over repeated spatial indices $i$. Viewing $\overline\Phi_{\rm fr}$ on $\{r=r_0\}$ through the affine coordinates $e$, its homogeneous lift to the cone $r(E)=\ell(E)>0$ is
	\begin{equation}
		\Phi_{\rm fr}(E,\psi)=\frac{r(E)}{r_0}\,
		\overline\Phi_{\rm fr}\!\left(\frac{r_0}{r(E)}E,\psi\right),
		\qquad r(E)=\ell(E)>0.
		\label{eq:homogeneouslift}
	\end{equation}
	By construction, $\Phi_{\rm fr}(tE,\psi)=t\Phi_{\rm fr}(E,\psi)$ at fixed $\psi$, and $\Phi_{\rm fr}$ restricts to $\overline\Phi_{\rm fr}$ on $r=r_0$. Because $\partial_{\psi^{ai}}\Phi_{\rm fr}$ is homogeneous of degree one in $\psi$, it vanishes identically at $\psi=0$ for all $E$; hence the mixed Hessian block $H_{E\psi}$ vanishes at the frozen reference point $(E_0,\psi=0)$ on $r=r_0$, where $H_{\rm red}$ reproduces Eq.~\eqref{eq:MSmatch} under $\lambda\chi_{E,0}=1$.
	
	If the Quevedo scalar prefactor $c(x)=\lambda\chi_E(x)>0$ is spatially constant, the vertical metric becomes $c^{-1}\operatorname{diag}(T_{\rm red}^{-1},\Delta t L\otimes I_d)$, and rescaling the drive by $c^{-1}$ recovers the same functional up to the overall factor $c^{-1}$. If instead $c(x)$ varies smoothly with position (bounded away from zero and infinity) while $T_{\rm red}$ and $L$ remain frozen, setting $A_c(x)=c(x)\operatorname{diag}(T_{\rm red},(\Delta t L)^{-1}\otimes I_d)$ with an unweighted physical reference current $j^{ai}$ yields the variable-coefficient functional
	\begin{equation*}
		\mathcal T_c[u]=\int_{\Omega_x}\left[\frac{1}{2c(x)}u_a(T_{\rm red}^{-1})^{ab}u_b+\frac{\Delta t}{2c(x)}L^{ab}\partial_i u_a\partial_i u_b-\Delta t\,j^{ai}\partial_i u_a\right]\dd V.
	\end{equation*}
	Its interior Euler--Lagrange equation is
	\begin{equation*}
		c^{-1}(T_{\rm red}^{-1})^{ab}u_b+\Delta t\,\partial_i\bigl(j^{ai}-c^{-1}L^{ab}\partial_i u_b\bigr)=0.
	\end{equation*}
	In terms of the weighted increments $\delta e^a:=c^{-1}(T_{\rm red}^{-1})^{ab}u_b$ and $\delta j^{ai}:=-c^{-1}L^{ab}\partial_i u_b$, this retains the conservative form $\delta e^a/\Delta t+\partial_i(j^{ai}+\delta j^{ai})=0$ with a spatially weighted constitutive map; recovering the unweighted M\&S balance instead requires a uniform normalization $c\equiv 1$ (or weighting the reference drive by the same factor $c^{-1}$).
	
	Returning to the normalized frozen block~\eqref{eq:MSmatch}, Theorem~\ref{thm:vertical-duality} gives the vertical metric
	\begin{equation}
		\begin{aligned}
			\overline h_c|_{\overline{\mathcal V}}
			&=A_c^{-1}
			=\operatorname{diag}\!\left(T_{\rm red}^{-1},\,\Delta t L\otimes I_d\right),\\
			(A_c^{-1})^{ab}&=(T_{\rm red}^{-1})^{ab},
			\qquad
			(A_c^{-1})^{ai,bj}=\Delta t L^{ab}\delta^{ij}.
		\end{aligned}
		\label{eq:verticalMS}
	\end{equation}
	In the sheared reduced Darboux coordinates $(e^a,\psi^{ai};\pi_a,\Pi_{ai})$ with $\overline\omega=\dd e^a\wedge\dd\pi_a+\dd\psi^{ai}\wedge\dd\Pi_{ai}$, write $Q_{e^a}:=\partial/\partial e^a$ and $Q_{\psi^{ai}}:=\partial/\partial\psi^{ai}$ for the Legendrian-tangent basis, and $P_{I_a}:=\partial/\partial\pi_a$ and $P_{X_{ai}}:=\partial/\partial\Pi_{ai}$ for the complementary vertical basis representing conjugate intensive increments at fixed $(e,\psi)$. Given an admissible increment field $u_a$ and a reference current $j^{ai}$, define the vertical variation and Legendrian-tangent drive by
	\begin{equation}
		V_u=u_aP_{I_a}-\partial_i u_a P_{X_{ai}},
		\qquad Y_{\rm MS}=\Delta t\,j^{ai} Q_{\psi^{ai}}.
		\label{eq:VYMS}
	\end{equation}
	Evaluating Eq.~\eqref{eq:verticalMS} and $\overline\omega$ on Eq.~\eqref{eq:VYMS} directly gives
	\begin{align}
		\overline h_c(V_u,V_u)
		&=u_a(T_{\rm red}^{-1})^{ab}u_b
		+\Delta t L^{ab}\partial_i u_a\partial_i u_b,
		\label{eq:MSquad}\\
		\overline\omega(V_u,Y_{\rm MS})
		&=\Delta t\,j^{ai}\partial_i u_a,
		\label{eq:MSdrive}
	\end{align}
	and therefore
	\begin{equation}
		\boxed{
			\begin{aligned}
				&\frac12\int_{\Omega_x}\overline h_c(V_u,V_u)\,\dd V
				-\int_{\Omega_x}\overline\omega(V_u,Y_{\rm MS})\,\dd V \\
				&\qquad=\int_{\Omega_x}\left[
				\frac12u_a(T_{\rm red}^{-1})^{ab}u_b
				-\Delta t\,j^{ai}\partial_i u_a
				+\frac{\Delta t}{2}L^{ab}\partial_i u_a\partial_i u_b
				\right]\dd V.
			\end{aligned}
		}
		\label{eq:MSexact}
	\end{equation}
	Under the normalization and orientation fixed in Eqs.~\eqref{eq:MSmatch}--\eqref{eq:MSdrive}, Eq.~\eqref{eq:MSexact} coincides algebraically with the M\&S incremental functional in the reduced independent variables, up to the boundary-term convention of Ref.~\cite{Magnenet2020}, taking $T_{\rm red}$, $L$, and the drive $j^{ai}$ as constitutive inputs. Reversing the sign convention of the generating potential reverses both the conjugate intensive coordinates and the orientation of the drive consistently.
	
	\begin{remark}[Convex-potential sign convention]
		In Ref.~\cite{Magnenet2020}, the Tisza stiffness $T$ entering the quadratic functional is positive definite \cite{Tisza1966}. Starting from a strictly concave equilibrium entropy $S_{\rm eq}$, the corresponding positive block in Eq.~\eqref{eq:MSmatch} is the reduced Hessian of the convex potential $\Phi_{\rm eq}=-S_{\rm eq}$, namely $T_{\rm red}=-D^2_e S_{\rm eq}$.
	\end{remark}
	
	\begin{remark}[Scale reduction of the Tisza block]
		For any potential that is degree-one homogeneous in all retained extensive coordinates, Euler's identity implies $H_{EE}E=0$ (Eq.~\eqref{eq:Eulerblocks}), so the unreduced equilibrium Hessian $H_{EE}$ is singular and admits no ordinary inverse. Forming the inverse Tisza block $T_{\rm red}^{-1}$ in Eq.~\eqref{eq:MSexact} therefore requires restricting to independent scale-reduced variables (or passing to a quotient), which is precisely the role of the contact reduction in Sec.~\ref{sec:reduction}.
	\end{remark}
	
	\subsection{Recovery of the implicit incremental balance law}
	
	For symmetric positive-definite $T_{\rm red}$ and $L$, the M\&S functional~\eqref{eq:MSexact} reads
	\begin{equation}
		\cT[u]=\int_{\Omega_x}\left[
		\frac12u_a(T_{\rm red}^{-1})^{ab}u_b
		-\Delta t\,j^{ai}\partial_i u_a
		+\frac{\Delta t}{2}L^{ab}\partial_i u_a\partial_i u_b
		\right]\dd V.
		\label{eq:TMS}
	\end{equation}
	Taking variations vanishing on the Dirichlet portion of $\partial\Omega_x$ (or keeping the corresponding boundary-work terms) and integrating by parts yields the interior Euler--Lagrange equation
	\begin{equation}
		\boxed{
			(T_{\rm red}^{-1})^{ab}u_b
			+\Delta t\,\partial_i\bigl(j^{ai}-L^{ab}\partial_i u_b\bigr)=0,
		}
		\label{eq:ELMS}
	\end{equation}
	or equivalently
	\begin{equation}
		(T_{\rm red}^{-1})^{ab}u_b
		=\Delta t\,\partial_i\bigl(L^{ab}\partial_i u_b-j^{ai}\bigr).
		\label{eq:ELMS2}
	\end{equation}
	Setting $\delta e^a:=(T_{\rm red}^{-1})^{ab}u_b$ and $\delta j^{ai}:=-L^{ab}\partial_i u_b$ recasts Eq.~\eqref{eq:ELMS} as the incremental conservation law
	\begin{equation}
		\frac{\delta e^a}{\Delta t}+\partial_i(j^{ai}+\delta j^{ai})=0.
		\label{eq:balanceincrement}
	\end{equation}
	If the reference flux obeys the frozen linear constitutive law $j^{ai}=-L^{ab}\partial_i I_{k,b}$ at step $k$, and one updates $I_{k+1,b}=I_{k,b}+u_b$ together with the linearized state increment $e^a_{k+1}-e^a_k=\delta e^a$, Eq.~\eqref{eq:balanceincrement} reduces to
	\begin{equation}
		\boxed{
			\frac{e^a_{k+1}-e^a_k}{\Delta t}
			=\partial_i\bigl(L^{ab}\partial_i I_{k+1,b}\bigr),
		}
		\label{eq:implicitbalance}
	\end{equation}
	which is one backward-Euler step with coefficients frozen at the reference state $z_k:\Omega_x\to\overline\cL_\Phi$. The linear flux--force law $j^{ai}=-L^{ab}\partial_i I_b$ together with the symmetry and positivity of $L$ enter here as constitutive inputs. A discrete-time nonlinear evolution is then obtained sequentially by updating the state, reference current, and metric matrix $A_c(z_k)$ along $\overline\cL_\Phi$ after each minimization, provided uniform positive definiteness of $A_c(z_k)$ (and of its Schur complement in the coupled case below) is maintained along the trajectory; Sec.~\ref{subsec:nonlinear-entropy} develops a globally entropy-stable nonlinear counterpart in the separable no-flux regime.
	
	\subsection{Nonseparable block coupling and the generalized vertical functional}
	
	We now drop the block-diagonal assumption~\eqref{eq:MSmatch} and consider a general frozen, scale-reduced matrix on the independent equilibrium and cumulative-flow coordinates:
	\begin{equation}
		A_c=\begin{pmatrix}T&C\\C^T&D\end{pmatrix}=A_c^T>0,
		\qquad C\ne0,
		\label{eq:nonsepA}
	\end{equation}
	where $T\in\mathbb R^{m\times m}$, $D\in\mathbb R^{md\times md}$, and $C\in\mathbb R^{m\times md}$, with $m=n-1$. Strict positivity of $A_c$ is equivalent to $D>0$ together with positivity of the Schur complement
	\begin{equation}
		\mathsf S:=T-CD^{-1}C^T>0.
		\label{eq:Schur}
	\end{equation}
	By block inversion, the vertical compatible metric of Theorem~\ref{thm:vertical-duality} takes the form
	\begin{equation}
		A_c^{-1}=\begin{pmatrix}
			\mathsf S^{-1}&-\mathsf S^{-1}CD^{-1}\\[1mm]
			-D^{-1}C^T\mathsf S^{-1}&D^{-1}+D^{-1}C^T\mathsf S^{-1}CD^{-1}
		\end{pmatrix}.
		\label{eq:nonsepInverse}
	\end{equation}
	For a field $u:\Omega_x\to\mathbb R^m$, define the vertical lift
	\begin{equation}
		\mathcal B u:=\binom{u}{-\nabla u},
		\qquad (\nabla u)_{ai}=\partial_i u_a,
		\label{eq:Boperator}
	\end{equation}
	where $\nabla u\in\mathbb R^{m\times d}$ is identified with its flattened vector in $\mathbb R^{md}$. Completing the square in Eq.~\eqref{eq:nonsepInverse} yields
	\begin{equation}
		\boxed{
			(\mathcal Bu)^TA_c^{-1}(\mathcal Bu)
			=\bigl(u+CD^{-1}\nabla u\bigr)^T\mathsf S^{-1}
			\bigl(u+CD^{-1}\nabla u\bigr)
			+ (\nabla u)^TD^{-1}\nabla u.
		}
		\label{eq:nonsepSquare}
	\end{equation}
	Thus the mixed block $C$ both replaces $T^{-1}$ by the Schur inverse $\mathsf S^{-1}$ and couples spatial gradients $\nabla u$ directly into the equilibrium increment.
	
	Prescribing a reference current $j$ with the same symplectic orientation as in Eq.~\eqref{eq:MSexact}, and writing $j:\nabla u:=j^{ai}\partial_i u_a$, we obtain the generalized incremental functional
	\begin{equation}
		\boxed{
			\mathcal T_C[u]=\frac12\int_{\Omega_x}
			(\mathcal Bu)^TA_c^{-1}(\mathcal Bu)\,\dd V
			-\Delta t\int_{\Omega_x}j:\nabla u\,\dd V.
		}
		\label{eq:nonsepFunctional}
	\end{equation}
	\begin{theorem}[Coupled weak and strong incremental equations]\label{thm:coupled-nonseparable}
		Assume $A_c(x)$ is measurable, symmetric, uniformly bounded, and uniformly positive definite on $\Omega_x$, and let $j\in L^2(\Omega_x;\mathbb R^{md})$. On $H^1_0(\Omega_x;\mathbb R^m)$ (or any closed subspace with homogeneous essential boundary conditions), the quadratic form in Eq.~\eqref{eq:nonsepFunctional} is continuous and coercive, so $\mathcal T_C$ admits a unique minimizer $u_*$. Writing
		\begin{equation}
			p:=A_c^{-1}\mathcal Bu=\binom{p_E}{p_\psi},
			\label{eq:nonsepMomentum}
		\end{equation}
		with $p_\psi$ and $j$ also viewed as $\mathbb R^{m\times d}$-valued fields under the identification $\mathbb R^{md}\cong\mathbb R^{m\times d}$, the weak Euler--Lagrange equation is
		\begin{equation}
			\int_{\Omega_x}\left[v^Tp_E-\nabla v:(p_\psi+\Delta t\,j)\right]\dd V=0
			\quad\text{for every admissible }v.
			\label{eq:nonsepWeak}
		\end{equation}
		For sufficiently smooth coefficients and fields, the corresponding strong equation (with row-wise divergence $(\operatorname{div}M)_a=\partial_i M_{ai}$) is
		\begin{equation}
			\boxed{p_E+\operatorname{div}(p_\psi+\Delta t\,j)=0.}
			\label{eq:nonsepStrong}
		\end{equation}
	\end{theorem}
	
	\begin{proof}
		Uniform boundedness and positivity of $A_c$ imply the same properties for $A_c^{-1}$, so there exist constants $c_0,C_0>0$ such that
		\[
		c_0\|u\|_{H^1}^2\leq\int_{\Omega_x}(\mathcal Bu)^TA_c^{-1}(\mathcal Bu)\,\dd V\leq C_0\|u\|_{H^1}^2.
		\]
		Since $u\mapsto\Delta t\int_{\Omega_x}j:\nabla u\,\dd V$ is bounded on $H^1(\Omega_x;\mathbb R^m)$, the Lax--Milgram theorem yields a unique minimizer. Differentiating Eq.~\eqref{eq:nonsepFunctional} along a variation $v$ with $\mathcal Bv=(v,-\nabla v)$ gives Eq.~\eqref{eq:nonsepWeak}, and integration by parts produces Eq.~\eqref{eq:nonsepStrong}.
	\end{proof}
	
	\begin{remark}[Natural Neumann and mixed boundary conditions]\label{rem:neumann}
		Because the coercivity bound $\int_{\Omega_x}(\mathcal Bu)^TA_c^{-1}(\mathcal Bu)\,\dd V \ge c_0(\|u\|_{L^2}^2+\|\nabla u\|_{L^2}^2)=c_0\|u\|_{H^1}^2$ holds on all of $H^1(\Omega_x;\mathbb R^m)$ without Poincar\'e's inequality, Theorem~\ref{thm:coupled-nonseparable} and Proposition~\ref{prop:projMS} extend directly to any closed subspace $\mathscr U\subseteq H^1(\Omega_x;\mathbb R^m)$, including mixed or purely natural boundary conditions on a Lipschitz domain $\Omega_x$. On the unconstrained part of $\partial\Omega_x$, integrating Eq.~\eqref{eq:nonsepWeak} by parts yields the natural zero-updated-flux condition $(p_\psi+\Delta t\,j)\mathbf n=0$ (with outward unit normal $\mathbf n$), which in the separable M\&S specialization reduces to $(j+\delta j)\mathbf n=0$. When $\mathscr U=H^1(\Omega_x;\mathbb R^m)$, testing Eq.~\eqref{eq:nonsepWeak} against the constant standard basis vectors $v=e_a\in\mathbb R^m$ yields exact global conservation $\int_{\Omega_x}p_E\,\dd V=0$.
	\end{remark}
	
	Theorem~\ref{thm:coupled-nonseparable} holds for any uniformly positive matrix field $A_c(x)$; interpreting $A_c$ as a scaled thermodynamic Hessian imposes an additional integrability requirement. Choose an affine reduced chart $\bar q^{\bar A}=(e^a,\psi^\mu)$ ($\bar A=1,\ldots,N-1$), with affine section embedding $E=E_c+\mathsf R_\Sigma e$, where $\mathsf R_\Sigma\in\mathbb R^{n\times m}$ has full column rank, $\ell(E_c)=c$, and $\ell(\mathsf R_\Sigma e)=0$. The restricted potential $\overline\Phi_{\rm sec}(e,\psi):=\Phi(E_c+\mathsf R_\Sigma e,\psi)$ has the reduced Hessian
	\begin{equation*}
		H_{\rm red}=\begin{pmatrix}
			T_H^{\rm red}&C_H^{\rm red}\\
			(C_H^{\rm red})^T&D_H
		\end{pmatrix},\qquad
		T_H^{\rm red}=\mathsf R_\Sigma^T H_{EE}\mathsf R_\Sigma,\quad
		C_H^{\rm red}=\mathsf R_\Sigma^T H_{E\psi},\quad
		D_H=H_{\psi\psi}.
	\end{equation*}
	In the reverse direction, for a smooth positive field $A_c(\bar q;x)$ to arise as a scaled reduced Hessian at fixed $x\in\Omega_x$, it is necessary that there exist a smooth nonvanishing multiplier $\rho_Q(\bar q;x)$ for which $M_{\bar A\bar B}:=\rho_Q^{-1}(A_c)_{\bar A\bar B}$ is symmetric and satisfies
	\begin{equation*}
		\partial_{\bar R} M_{\bar A\bar B}=\partial_{\bar B} M_{\bar A\bar R}
		\qquad\text{for all affine reduced indices }\bar A,\bar B,\bar R.
	\end{equation*}
	On any simply connected affine coordinate patch, symmetry and these integrability conditions are also locally sufficient to reconstruct a reduced potential $\overline\Phi_{\rm sec}$ (unique up to an affine function) with $D^2\overline\Phi_{\rm sec}=M$. Here derivatives are taken in the affine thermodynamic coordinates at fixed $x$; in a nonlinear shape chart $y$, the Hessian must first be pulled back tensorially from the affine chart. Fixing the specific type-I multiplier $\rho_Q=\lambda\chi_E$ further requires self-consistency with $\chi_E=E^aI_a$ and degree-one homogeneity prior to reduction.
	
	Setting $C=0$, $T=T_{\rm red}$, and $D=(\Delta t L)^{-1}\otimes I_d$ recovers the separable M\&S functional and balance law~\eqref{eq:TMS}--\eqref{eq:ELMS}. For $C\ne0$, the off-diagonal blocks of $A_c^{-1}$ generate a coupled increment law driven by the scale-weighted mixed Hessian $C=\lambda\chi_E C_H^{\rm red}$ (reducing to $C_H^{\rm red}$ when $\lambda\chi_E=1$). Writing $X_\mu:=\partial_{\psi^\mu}\overline\Phi_{\rm sec}$ and $I_a^{\rm red}:=\partial_{e^a}\overline\Phi_{\rm sec}$, symmetry of mixed partial derivatives gives
	\begin{equation*}
		(C_H^{\rm red})_{a\mu}
		=\frac{\partial X_\mu}{\partial e^a}\bigg|_{\psi}
		=\frac{\partial I_a^{\rm red}}{\partial\psi^\mu}\bigg|_e.
	\end{equation*}
	A nonzero block $C_H^{\rm red}$ thus reflects cross-dependence between equilibrium conjugate variables and conjugate transport affinities within one integrable generating potential. Physically, such couplings naturally arise when $\psi$ represents an extended internal-relaxation, flux-memory, or thermoelastic--diffusive coordinate in extended irreversible thermodynamics \cite{Jou2010}, and must be specified constitutively beyond local equilibrium. Although similar in spirit to enlarged state spaces in GENERIC and irreversible port-Hamiltonian formalisms \cite{GrmelaOttinger1997,EberardMaschkeVanDerSchaft2007}, the mixed Hessian block $C$ is distinct both from Onsager cross coefficients $L_{12}$ and from Poisson or Dirac interconnection operators.
	
	To see which part of $C$ enters the bulk PDE, consider first one spatial dimension, where Eqs.~\eqref{eq:nonsepSquare}--\eqref{eq:nonsepFunctional} contain the mixed term $\int u^T\mathsf K_C(x)u'\,\dd x$ with $\mathsf K_C:=\mathsf S^{-1}CD^{-1}$. Splitting $\mathsf K_C=\mathsf K_{\rm sym}+\mathsf K_{\rm skew}$ into symmetric and skew-symmetric parts, integration by parts yields the interior Euler--Lagrange contribution
	\begin{equation*}
		(\mathsf K_C-\mathsf K_C^T)u'-(\mathsf K_C^T)'u
		=2\mathsf K_{\rm skew}u'-\mathsf K_{\rm sym}'u+\mathsf K_{\rm skew}'u.
	\end{equation*}
	For constant coefficients, $\mathsf K_{\rm sym}$ forms a total derivative $\tfrac12(u^T\mathsf K_{\rm sym}u)'$ and acts purely on the boundary, whereas $\mathsf K_{\rm skew}$ produces the first-order gyroscopic operator $2\mathsf K_{\rm skew}\partial_x$; spatially varying $\mathsf K_{\rm sym}(x)$ contributes only the zeroth-order bulk term $-\mathsf K_{\rm sym}'u$ (plus its boundary term), while $\mathsf K_{\rm skew}(x)$ contributes both $2\mathsf K_{\rm skew}u'$ and $\mathsf K_{\rm skew}'u$. In $d\ge2$ spatial dimensions, writing the mixed pairing in spatial blocks as $\sum_{i=1}^d u^T\mathsf K_C^{(i)}(x)\,\partial_i u$ with $\mathsf K_C^{(i)}\in\mathbb R^{m\times m}$ gives the same symmetric/skew decomposition along each direction $i$, with interior contribution $\sum_{i=1}^d\bigl[2\mathsf K_{\rm skew}^{(i)}\partial_i u-(\partial_i\mathsf K_{\rm sym}^{(i)})u+(\partial_i\mathsf K_{\rm skew}^{(i)})u\bigr]$; constant symmetric blocks $\mathsf K_{\rm sym}^{(i)}$ again collapse to a pure divergence $\tfrac12\sum_{i=1}^d\partial_i\bigl(u^T\mathsf K_{\rm sym}^{(i)}u\bigr)$ and contribute only on the boundary. In particular, for a single reduced equilibrium channel ($m=1$, such as pure heat conduction), each spatial block $\mathsf K_C^{(i)}$ is a scalar and hence purely symmetric ($\mathsf K_{\rm skew}^{(i)}=0$), so with constant coefficients $C$ produces no first-order bulk operator and acts solely through the Schur complement $\mathsf S$ and boundary terms. For $m\ge2$ coupled channels, however, symmetry of the full Hessian $H_{\rm red}$ imposes no symmetry condition on the equilibrium--process cross block $C_H^{\rm red}$ in the channel indices, so $\mathsf K_{\rm skew}^{(i)}$ is generically nonzero and survives in the interior PDE, as tested in Sec.~\ref{sec:nonsep}. Moreover, when $D=(\Delta t L)^{-1}\otimes I_d$ with $T>0$, $L>0$, and $C$ bounded independently of $\Delta t$, one has $CD^{-1}C^T=\Delta t\,C(L\otimes I_d)C^T=O(\Delta t)$. Consequently, positivity of the Schur complement $\mathsf S$ (and hence of $A_c$) holds automatically for sufficiently small $\Delta t>0$, while the effective coupling $\mathsf K_C=\mathsf S^{-1}CD^{-1}=O(\Delta t)$ scales at the same $O(\Delta t)$ order as both the transport block $D^{-1}$ and the driving term in Eq.~\eqref{eq:nonsepFunctional}.
	
	\begin{remark}[Time-reversal and spatial parity of multi-channel coupling]
		Because $\psi^{ai}$ represents a \emph{cumulative} flow satisfying $\partial_t\psi^{ai}=j^{ai}$ rather than an instantaneous flux, it is even under time reversal ($t\mapsto -t$, $j\mapsto -j$) whenever the extensive equilibrium states $e^a$ are even. A bilinear cross term $e^T C\psi$ in the extended potential $\overline\Phi(e,\psi)$ is therefore compatible with time-reversal invariance even without magnetic fields or background rotation, unlike a linear state--flux coupling in standard extended irreversible thermodynamics \cite{Jou2010}, where instantaneous fluxes are time-reversal odd and linear cross terms require odd Casimir parameters. Under spatial inversion ($\mathbf x\mapsto -\mathbf x$), however, scalar equilibrium densities $e^a$ are even while polar currents $j^{ai}$ and cumulative flows $\psi^{ai}$ are odd; hence the mixed block $C_{a,bi}$ transforms as a polar vector and vanishes in centrosymmetric media by Curie's principle. Furthermore, because $C$ connects two distinct coordinate sectors ($e$ and $\psi$), symmetry of $H_{\rm red}$ imposes no symmetry constraint on the channel indices of $C$ for $m\ge2$; a nonzero bulk skew block $\mathsf K_{\rm skew}^{(i)}$ is therefore algebraically consistent with a symmetric generating Hessian, while its physical realization requires a non-centrosymmetric (polar) or spatially parity-breaking medium with an asymmetric constitutive cross-susceptibility between equilibrium densities and cumulative displacements.
	\end{remark}
	
	\begin{proposition}[The M\&S-type functional as an orthogonal projection]\label{prop:projMS}
		Assume $A_c(x)$ is measurable, symmetric, uniformly bounded, and uniformly positive definite on the reduced tangent bundle $E_\Sigma$, and let $j\in L^2(\Omega_x;\mathbb R^{md})$. Equip $\mathscr H_A:=L^2(\Omega_x,E_\Sigma)$ with the inner product
		\[
		\langle v,w\rangle_A:=\int_{\Omega_x}v^TA_cw\,\dd V,
		\]
		and let $\mathscr U\subseteq H^1(\Omega_x;\mathbb R^m)$ be a closed subspace. Define
		\[
		\mathcal K_Au:=A_c^{-1}\mathcal Bu,
		\qquad w_{\rm free}:=\binom{0}{\Delta t\,j}\in\mathscr H_A,
		\]
		with components ordered as (equilibrium, cumulative-flow), so that $w_{\rm free}$ is the tangent-frame coordinate representative of $Y_{\rm MS}$. Then $\mathcal K_A:\mathscr U\to\mathscr H_A$ is injective with closed range, and
		\begin{equation}
			\boxed{\mathcal T_C[u]
				=\frac12\|\mathcal K_Au+w_{\rm free}\|_A^2
				-\frac12\|w_{\rm free}\|_A^2.}
			\label{eq:MSprojectionform}
		\end{equation}
		If $P_A:\mathscr H_A\to\Ran\mathcal K_A$ denotes the $A_c$-orthogonal projection, then the unique minimizer $u_*\in\mathscr U$ satisfies
		\begin{equation}
			\boxed{\mathcal K_Au_*=-P_Aw_{\rm free},\qquad
				\min_{u\in\mathscr U}\mathcal T_C[u]=-\frac12\|P_Aw_{\rm free}\|_A^2.}
			\label{eq:MSprojectionresult}
		\end{equation}
		Moreover, setting $v:=\mathcal K_Au$, $V_u:=J_{A_c}v\in\overline{\mathcal V}$, and $Y_{\rm cov}:=-J_{A_c}w_{\rm free}\in\overline{\mathcal V}$, the vertical and tangent linear pairings agree pointwise:
		\begin{equation}
			-\overline\omega(V_u,Y_{\rm MS})
			=\overline h_c(v,w_{\rm free})
			=-\overline\omega(v,Y_{\rm cov}).
			\label{eq:verticaltangentdrivebridge}
		\end{equation}
		Hence $\mathcal T_C$ is the exact instance of the covector-driven action of Sec.~\ref{sec:covector} with process map $\mathcal K_A$, pointwise driving covector $f_{{\rm MS},x}(v):=\overline\omega_{z(x)}(v,Y_{\rm cov}(x))=-\overline h_{c,x}(v,w_{\rm free}(x))$ (integrating to $-\langle v,w_{\rm free}\rangle_A$), and Riesz representative $F=-w_{\rm free}$.
	\end{proposition}
	
	\begin{proof}
		Because $A_c^{-1}$ is uniformly positive definite, there exists $c_0>0$ such that
		\[
		\|\mathcal K_Au\|_A^2
		=\int_{\Omega_x}(\mathcal Bu)^TA_c^{-1}(\mathcal Bu)\,\dd V
		\ge c_0\int_{\Omega_x}(|u|^2+|\nabla u|^2)\,\dd V
		=c_0\|u\|_{H^1}^2,
		\]
		showing that $\mathcal K_A$ is bounded below on $\mathscr U$, hence injective with closed range. Since $A_c\mathcal K_Au=\mathcal Bu$, we also have
		\[
		\langle\mathcal K_Au,w_{\rm free}\rangle_A
		=\int_{\Omega_x}(\mathcal Bu)^Tw_{\rm free}\,\dd V
		=-\Delta t\int_{\Omega_x} j:\nabla u\,\dd V.
		\]
		Completing the square yields Eq.~\eqref{eq:MSprojectionform}, and the Hilbert projection theorem gives Eq.~\eqref{eq:MSprojectionresult} together with uniqueness of $u_*$.
		
		To verify Eq.~\eqref{eq:verticaltangentdrivebridge}, observe from Eq.~\eqref{eq:JAmatrix} that in the adapted Darboux frame, $J_{A_c}$ maps the tangent representative $v=A_c^{-1}\mathcal Bu$ to the vertical vector $V_u=J_{A_c}v$ with coordinates $\mathcal Bu=(u,-\nabla u)$. Compatibility $\overline h_c(\cdot,\cdot)=\overline\omega(\cdot,J_{A_c}\cdot)$ and skew-symmetry of $\overline\omega$ then give
		\[
		-\overline\omega(V_u,Y_{\rm MS})
		=-\overline\omega(J_{A_c}v,w_{\rm free})
		=\overline\omega(v,J_{A_c}w_{\rm free})
		=\overline h_c(v,w_{\rm free})
		=-\overline\omega(v,-J_{A_c}w_{\rm free})
		=-\overline\omega(v,Y_{\rm cov}),
		\]
		where we used $\overline\omega(J_{A_c}v,w_{\rm free})=-\overline\omega(v,J_{A_c}w_{\rm free})$ (equivalently $J_{A_c}^T\Omega=-\Omega J_{A_c}$). Integrating over $\Omega_x$ identifies $\mathcal T_C[u]$ with $\cA[u;f_{\rm MS}]$ in Sec.~\ref{sec:covector}.
	\end{proof}
	
	\begin{corollary}[A priori projection stability bound]\label{cor:projectionbound}
		Under the hypotheses of Proposition~\ref{prop:projMS}, let $D$ denote the lower-right cumulative-flow block of $A_c$. Then
		\begin{equation}
			\|\mathcal K_Au_*\|_A^2\leq\|w_{\rm free}\|_A^2=\Delta t^2\int_{\Omega_x}j^TDj\,\dd V,
			\qquad -\frac{\Delta t^2}{2}\int_{\Omega_x}j^TDj\,\dd V\leq\min_{u\in\mathscr U}\mathcal T_C[u]\leq0.
			\label{eq:projectionbound}
		\end{equation}
		In the separable case $D=(\Delta t L)^{-1}\otimes I_d$, the first bound reduces to
		\begin{equation*}
			\|\mathcal K_Au_*\|_A^2\leq\Delta t\int_{\Omega_x}j^T(L^{-1}\otimes I_d)j\,\dd V.
		\end{equation*}
	\end{corollary}
	
	\begin{proof}
		Nonexpansiveness of the orthogonal projection gives $\|P_Aw_{\rm free}\|_A\leq\|w_{\rm free}\|_A$, which combined with Eq.~\eqref{eq:MSprojectionresult} yields Eq.~\eqref{eq:projectionbound}. Since $w_{\rm free}=(0,\Delta t\,j)^T$, only the lower-right block $D$ contributes to $\|w_{\rm free}\|_A^2$; substituting $D=(\Delta t L)^{-1}\otimes I_d$ gives the final inequality.
	\end{proof}
	
	Proposition~\ref{prop:projMS} thus links the tangent-space action of Sec.~\ref{sec:covector} directly to the vertical incremental functional via $J_{A_c}$ and the inverse-Hessian map $\mathcal K_A=A_c^{-1}\mathcal B$, while preserving the distinction between the Legendrian-tangent drive $Y_{\rm MS}$ and its rotated vertical representative $Y_{\rm cov}=-J_{A_c}w_{\rm free}$.
	
	\subsection{The closed contact two-form and the separate process-invariance criterion}
	
	In the unreduced contact space, the symplectic two-form on $\ker\eta$ is $\omega_c:=\dd\eta$ (preserved by the strict shear~\eqref{eq:shear} and descending on the reduced space of Theorem~\ref{thm:scale-reduction} to $\overline\omega=\dd\overline\eta$), whereas the AII convention of Ref.~\cite{Magnenet2020} uses the opposite sign, $\Omega_c:=-\dd\eta=-\omega_c$. With this sign convention, the linear pairing $-\overline\omega(V_u,Y_{\rm MS})$ in Eq.~\eqref{eq:MSexact} coincides with $+\overline\Omega_c(V_u,Y_{\rm MS})$, where $\overline\Omega_c:=-\dd\overline\eta$ is the reduced counterpart of $\Omega_c$. Explicitly, in the unreduced Darboux coordinates,
	\begin{equation}
		\Omega_c:=-\dd\eta
		=\dd I_a\wedge\dd E^a+\dd X_\mu\wedge\dd\psi^\mu,
		\qquad \dd\Omega_c=0.
		\label{eq:contactAII}
	\end{equation}
	Along an evolution graph $\iota_{\rm ev}$ satisfying $\dd\psi^\mu=j^\mu\dd t$, its pullback is
	\begin{equation}
		\iota_{\rm ev}^*\Omega_c
		=\dd I_a\wedge\dd E^a+j^\mu\dd X_\mu\wedge\dd t.
		\label{eq:evolutionAII}
	\end{equation}
	While $\Omega_c$ is automatically closed, establishing invariance of a process-level integral invariant under a prescribed evolution vector field requires additional structure: an explicit process form, its domain, and the corresponding Lie-derivative calculation.
	
	For comparison, Magnenet and Schmittbuhl introduce the process five-form (in the notation of Ref.~\cite{Magnenet2020})
	\begin{equation}
		\Theta_{\rm MS}=\bigl(\dd I_k\wedge\dd e_k
		+j_\alpha\dd X_\alpha\wedge\dd t\bigr)\wedge\vol,
		\label{eq:ThetaMS}
	\end{equation}
	and connect its invariance under their evolution field to symmetry of the Tisza and Onsager matrices. Giving an intrinsic geometric formulation of that invariance requires separating thermodynamic-state differentials from spacetime pullbacks on a product manifold, which lies outside our present scope. Accordingly, the results proved above do not depend on the Appendix-C invariance calculation of Ref.~\cite{Magnenet2020}; instead, they rest directly on the exact closed two-form~\eqref{eq:contactAII} and the Hilbert-space projection construction, with Onsager symmetry ($L=L^T$) and nonnegativity of the symmetric part $L_s:=\tfrac12(L+L^T)\succeq0$ taken as explicit constitutive hypotheses (strengthened to strict positivity $L=L^T>0$ whenever $(\Delta t L)^{-1}$ is formed in the separable realization).
	
	\subsection{Nonlinear entropy-stable incremental scheme in the separable regime}
	\label{subsec:nonlinear-entropy}
	
	In the separable regime ($C=0$) with no-flux boundary conditions, the frozen-Hessian M\&S functional~\eqref{eq:TMS} admits a natural nonlinear extension whose multi-step implicit evolution satisfies exact conservation, a discrete entropy-production inequality, and geometric convergence to homogeneous equilibrium. While Bregman-proximal and minimizing-movement discretizations of dissipative gradient flows are well established in convex analysis and PDE theory \cite{Eckstein1993,Jordan1998}, recording this realization here makes precise how the quadratic vertical functional of Sec.~\ref{sec:vertical} arises as the second-order tangent approximation of an entropy-stable nonlinear scheme.
	
	Let $\Omega_x\subset\mathbb R^d$ be a bounded, connected Lipschitz domain, let $s_{\rm eq}(e)$ be the reduced equilibrium entropy density for $e:\Omega_x\to\mathbb R^m$, and set $\Phi_{\rm eq}(e):=-s_{\rm eq}(e)$ as in Sec.~\ref{sec:vertical}, with conjugate intensive variables $I=\nabla_e\Phi_{\rm eq}(e)$ and reduced equilibrium Hessian $T_{\rm red}(e)=D^2_e\Phi_{\rm eq}(e)$. Fix $\Delta t>0$ and assume:
	\begin{enumerate}
		\item $\Phi_{\rm eq}\in C^2(\mathbb R^m)$ is uniformly convex with bounded Hessian: there exist constants $0<\alpha\le\beta<\infty$ such that
		\begin{equation}
			\alpha I_m\preceq D^2_e\Phi_{\rm eq}(e)\preceq \beta I_m
			\qquad\text{for all }e\in\mathbb R^m.
			\label{eq:nl-assumptions}
		\end{equation}
		\item At each step $k\ge0$, the transport matrix $L_k:\Omega_x\to\mathbb R^{m\times m}$ (which may be fixed in time or frozen at the previous state, $L_k(x)=L(x,e_k(x))$) is measurable, symmetric, and uniformly elliptic with step-independent constants $0<c_L\le C_L<\infty$:
		\begin{equation}
			c_L I_m\preceq L_k(x)\preceq C_L I_m
			\qquad\text{for a.e. }x\in\Omega_x.
			\label{eq:nl-ellipticity}
		\end{equation}
		\item The initial state satisfies $e_0\in H^1(\Omega_x;\mathbb R^m)$, with $I_0:=\nabla_e\Phi_{\rm eq}(e_0)$.
	\end{enumerate}
	
	By Eq.~\eqref{eq:nl-assumptions}, the Legendre--Fenchel dual $\Phi_{\rm eq}^*(I):=\sup_{e\in\mathbb R^m}\{I^Te-\Phi_{\rm eq}(e)\}$ belongs to $C^2(\mathbb R^m)$, $\nabla\Phi_{\rm eq}$ and $\nabla\Phi_{\rm eq}^*$ are globally Lipschitz inverses with $e=\nabla\Phi_{\rm eq}^*(I)$ and $D^2\Phi_{\rm eq}^*(I)=[D^2_e\Phi_{\rm eq}(e)]^{-1}$, and
	\begin{equation}
		\beta^{-1}I_m\preceq D^2\Phi_{\rm eq}^*(I)\preceq\alpha^{-1}I_m
		\qquad\text{for all }I\in\mathbb R^m.
		\label{eq:nl-dual-bounds}
	\end{equation}
	Define the Bregman divergence of a differentiable convex function $\psi$ by $D_\psi(I\,\|\,\tilde I):=\psi(I)-\psi(\tilde I)-\nabla\psi(\tilde I)^T(I-\tilde I)$, and write $|\nabla w|_{L_k}^2:=\sum_{i=1}^d(\partial_i w)^TL_k(x)(\partial_i w)$ for $w\in H^1(\Omega_x;\mathbb R^m)$. Given $(e_k,I_k)$ with $I_k=\nabla_e\Phi_{\rm eq}(e_k)$, replace the frozen quadratic equilibrium block in Eq.~\eqref{eq:TMS} by $D_{\Phi_{\rm eq}^*}(I_k+u\,\|\,I_k)$ and minimize over $u\in H^1(\Omega_x;\mathbb R^m)$ the nonlinear functional
	\begin{equation}
		\boxed{
			\mathcal F_k[u]:=\int_{\Omega_x}\left[
			D_{\Phi_{\rm eq}^*}(I_k+u\,\|\,I_k)
			+\frac{\Delta t}{2}|\nabla(I_k+u)|_{L_k}^2
			\right]\dd V,
		}
		\label{eq:nl-functional}
	\end{equation}
	updating $I_{k+1}:=I_k+u_k$ and $e_{k+1}:=\nabla\Phi_{\rm eq}^*(I_{k+1})$.
	
	\begin{theorem}[Nonlinear entropy-stable incremental evolution in the separable regime]\label{thm:nonlinear-entropy}
		Under assumptions~\eqref{eq:nl-assumptions}--\eqref{eq:nl-ellipticity} and $e_0\in H^1(\Omega_x;\mathbb R^m)$, for every fixed $\Delta t>0$ and every step $k\ge0$ the functional~\eqref{eq:nl-functional} admits a unique minimizer $u_k\in H^1(\Omega_x;\mathbb R^m)$, and the resulting sequence $(e_k,I_k)_{k\ge0}\subset H^1(\Omega_x;\mathbb R^m)^2$ satisfies:
		\begin{enumerate}
			\item \emph{Discrete weak and strong balance:} For every $v\in H^1(\Omega_x;\mathbb R^m)$,
			\begin{equation}
				\int_{\Omega_x}\left[
				(e_{k+1}-e_k)^Tv
				+\Delta t\sum_{i=1}^d(\partial_i v)^TL_k(\partial_i I_{k+1})
				\right]\dd V=0.
				\label{eq:nl-weak}
			\end{equation}
			Whenever sufficiently regular, this is equivalent to
			\begin{equation}
				\frac{e_{k+1}-e_k}{\Delta t}=\operatorname{div}(L_k\nabla I_{k+1}),
				\qquad I_{k+1}=\nabla_e\Phi_{\rm eq}(e_{k+1}),
				\label{eq:nl-strong}
			\end{equation}
			subject to the natural no-flux boundary condition $(L_k\nabla I_{k+1})\mathbf n=0$ on $\partial\Omega_x$.
			\item \emph{Exact conservation:}
			\begin{equation}
				\int_{\Omega_x}e_{k+1}\,\dd V=\int_{\Omega_x}e_k\,\dd V.
				\label{eq:nl-conservation}
			\end{equation}
			\item \emph{Discrete entropy production:} The total equilibrium entropy $S_k:=\int_{\Omega_x}s_{\rm eq}(e_k)\,\dd V=-\int_{\Omega_x}\Phi_{\rm eq}(e_k)\,\dd V$ obeys
			\begin{equation}
				\boxed{
					S_{k+1}-S_k
					=\Delta t\,\mathcal D_{k+1}
					+\int_{\Omega_x}D_{\Phi_{\rm eq}}(e_k\,\|\,e_{k+1})\,\dd V
					\ge\Delta t\,\mathcal D_{k+1}\ge0,
				}
				\label{eq:nl-entropy-ineq}
			\end{equation}
			where $\mathcal D_{k+1}:=\int_{\Omega_x}|\nabla I_{k+1}|_{L_k}^2\,\dd V$.
			\item \emph{Geometric convergence to homogeneous equilibrium:} Let $e_{\rm eq}:=|\Omega_x|^{-1}\int_{\Omega_x}e_0\,\dd V$, define the relative energy
			\begin{equation}
				\mathcal E_k:=\int_{\Omega_x}D_{\Phi_{\rm eq}}(e_k\,\|\,e_{\rm eq})\,\dd V
				=\int_{\Omega_x}\bigl[\Phi_{\rm eq}(e_k)-\Phi_{\rm eq}(e_{\rm eq})-\nabla_e\Phi_{\rm eq}(e_{\rm eq})^T(e_k-e_{\rm eq})\bigr]\dd V,
				\label{eq:nl-rel-energy}
			\end{equation}
			and let $C_P>0$ be the Poincar\'e--Wirtinger constant of $\Omega_x$. With $\lambda_0:=2c_L\alpha^2/(\beta C_P^2)>0$, one has
			\begin{equation}
				\boxed{
					\mathcal E_k\le(1+\lambda_0\Delta t)^{-k}\mathcal E_0,
					\qquad
					\|e_k-e_{\rm eq}\|_{L^2(\Omega_x)}^2
					\le\frac{2\mathcal E_0}{\alpha}(1+\lambda_0\Delta t)^{-k},
				}
				\label{eq:nl-decay}
			\end{equation}
			so that $e_k\to e_{\rm eq}$ strongly in $L^2(\Omega_x;\mathbb R^m)$.
		\end{enumerate}
	\end{theorem}
	
	\begin{proof}
		Because $\nabla_e\Phi_{\rm eq}$ and $\nabla\Phi_{\rm eq}^*$ are $C^1$ and globally Lipschitz (with constants $\beta$ and $\alpha^{-1}$, respectively), $I_0=\nabla_e\Phi_{\rm eq}(e_0)\in H^1(\Omega_x;\mathbb R^m)$ and, inductively, $I_k\in H^1$ implies $e_k=\nabla\Phi_{\rm eq}^*(I_k)\in H^1$ with $\partial_i I_k=D^2_e\Phi_{\rm eq}(e_k)\partial_i e_k$ a.e. in $\Omega_x$.
		
		\emph{Step 1 (Existence and uniqueness).} Setting $w:=I_k+u$, minimizing $\mathcal F_k[u]$ over $u\in H^1(\Omega_x;\mathbb R^m)$ is equivalent to minimizing $\widetilde{\mathcal F}_k[w]:=\int_{\Omega_x}\bigl[D_{\Phi_{\rm eq}^*}(w\,\|\,I_k)+\tfrac{\Delta t}{2}|\nabla w|_{L_k}^2\bigr]\dd V$ over $w\in H^1(\Omega_x;\mathbb R^m)$. By Eqs.~\eqref{eq:nl-ellipticity}--\eqref{eq:nl-dual-bounds}, $\widetilde{\mathcal F}_k[I_k]\le\tfrac{\Delta t C_L}{2}\|\nabla I_k\|_{L^2}^2<\infty$ and
		\[
		\frac{1}{2\beta}\|w-I_k\|_{L^2}^2+\frac{\Delta t\,c_L}{2}\|\nabla w\|_{L^2}^2
		\le\widetilde{\mathcal F}_k[w]
		\le\frac{1}{2\alpha}\|w-I_k\|_{L^2}^2+\frac{\Delta t\,C_L}{2}\|\nabla w\|_{L^2}^2,
		\]
		so $\widetilde{\mathcal F}_k$ is proper, coercive, convex, and norm-continuous (hence weakly lower semicontinuous) on $H^1(\Omega_x;\mathbb R^m)$. By the direct method of the calculus of variations, a minimizer $I_{k+1}\in H^1(\Omega_x;\mathbb R^m)$ exists; strong convexity of $\Phi_{\rm eq}^*$ renders $\widetilde{\mathcal F}_k$ strictly convex and makes $I_{k+1}$ (and hence $u_k=I_{k+1}-I_k$) unique. Global Lipschitz regularity of $\nabla\Phi_{\rm eq}^*$ yields $e_{k+1}=\nabla\Phi_{\rm eq}^*(I_{k+1})\in H^1(\Omega_x;\mathbb R^m)$, closing the induction.
		
		\emph{Step 2 (Euler--Lagrange equation and conservation).} For any $v\in H^1(\Omega_x;\mathbb R^m)$ and $0<|\varepsilon|\le1$, the mean value theorem and the $\alpha^{-1}$-Lipschitz bound on $\nabla\Phi_{\rm eq}^*$ dominate the difference quotient of $D_{\Phi_{\rm eq}^*}(I_{k+1}+\varepsilon v\,\|\,I_k)$ uniformly in $\varepsilon$ by $\alpha^{-1}(|I_{k+1}-I_k|+|v|)|v|\in L^1(\Omega_x)$. Differentiating under the integral via dominated convergence and using $\nabla\Phi_{\rm eq}^*(I_{k+1})=e_{k+1}$ and $\nabla\Phi_{\rm eq}^*(I_k)=e_k$ yields Eq.~\eqref{eq:nl-weak}; integration by parts gives Eq.~\eqref{eq:nl-strong} and the natural boundary condition $(L_k\nabla I_{k+1})\mathbf n=0$. Choosing any constant vector $v\in\mathbb R^m$ in Eq.~\eqref{eq:nl-weak} gives $v^T\int_{\Omega_x}(e_{k+1}-e_k)\,\dd V=0$, proving Eq.~\eqref{eq:nl-conservation}.
		
		\emph{Step 3 (Discrete entropy production).} Testing Eq.~\eqref{eq:nl-weak} with $v=I_{k+1}\in H^1(\Omega_x;\mathbb R^m)$ yields $\int_{\Omega_x}I_{k+1}^T(e_{k+1}-e_k)\,\dd V=-\Delta t\,\mathcal D_{k+1}$. Using $\nabla_e\Phi_{\rm eq}(e_{k+1})=I_{k+1}$, the definition of $D_{\Phi_{\rm eq}}(e_k\,\|\,e_{k+1})$ rearranges to
		\[
		\Phi_{\rm eq}(e_k)-\Phi_{\rm eq}(e_{k+1})
		=-I_{k+1}^T(e_{k+1}-e_k)+D_{\Phi_{\rm eq}}(e_k\,\|\,e_{k+1}).
		\]
		Integrating over $\Omega_x$ and invoking $D_{\Phi_{\rm eq}}\ge0$ and $L_k\succeq c_L I_m>0$ yields Eq.~\eqref{eq:nl-entropy-ineq}.
		
		\emph{Step 4 (Geometric convergence).} By Eq.~\eqref{eq:nl-conservation}, $e_k-e_{\rm eq}$ has zero spatial mean for every $k\ge0$. From Eq.~\eqref{eq:nl-assumptions}, the relative energy satisfies $\tfrac{\alpha}{2}\|e_k-e_{\rm eq}\|_{L^2}^2\le\mathcal E_k\le\tfrac{\beta}{2}\|e_k-e_{\rm eq}\|_{L^2}^2$. Writing $|\nabla w|^2:=\sum_{i=1}^d|\partial_i w|^2$ for the squared Frobenius norm, applying the Poincar\'e--Wirtinger inequality componentwise, and using $|\partial_i I_{k+1}|=|D^2_e\Phi_{\rm eq}(e_{k+1})\partial_i e_{k+1}|\ge\alpha|\partial_i e_{k+1}|$ a.e., we obtain
		\[
		\mathcal E_{k+1}
		\le\frac{\beta}{2}\|e_{k+1}-e_{\rm eq}\|_{L^2}^2
		\le\frac{\beta C_P^2}{2}\|\nabla e_{k+1}\|_{L^2}^2
		\le\frac{\beta C_P^2}{2\alpha^2}\|\nabla I_{k+1}\|_{L^2}^2
		\le\frac{\beta C_P^2}{2c_L\alpha^2}\mathcal D_{k+1}
		=\frac{1}{\lambda_0}\mathcal D_{k+1}.
		\]
		Because $\int_{\Omega_x}(e_{k+1}-e_k)\,\dd V=0$, the linear terms in $\mathcal E_k-\mathcal E_{k+1}$ cancel, so $\mathcal E_k-\mathcal E_{k+1}=S_{k+1}-S_k\ge\Delta t\,\mathcal D_{k+1}\ge\lambda_0\Delta t\,\mathcal E_{k+1}$. Hence $(1+\lambda_0\Delta t)\mathcal E_{k+1}\le\mathcal E_k$, and induction together with $\tfrac{\alpha}{2}\|e_k-e_{\rm eq}\|_{L^2}^2\le\mathcal E_k$ establishes Eq.~\eqref{eq:nl-decay}.
	\end{proof}
	
	To relate Eq.~\eqref{eq:nl-functional} directly to the frozen-Hessian M\&S functional~\eqref{eq:TMS}, set $j_k^{ai}:=-L_k^{ab}\partial_i I_{k,b}$. Expanding $|\nabla(I_k+u)|_{L_k}^2$ gives the exact identity
	\begin{equation}
		\mathcal F_k[u]-\mathcal F_k[0]
		=\int_{\Omega_x}\left[
		D_{\Phi_{\rm eq}^*}(I_k+u\,\|\,I_k)
		-\Delta t\,j_k:\nabla u
		+\frac{\Delta t}{2}|\nabla u|_{L_k}^2
		\right]\dd V.
		\label{eq:nl-ms-relation}
	\end{equation}
	Because $D_{\Phi_{\rm eq}^*}(I_k+u\,\|\,I_k)=\tfrac12 u^TD^2\Phi_{\rm eq}^*(I_k)u+o(|u|^2)=\tfrac12 u^TT_{\rm red}(e_k)^{-1}u+o(|u|^2)$ pointwise as $|u|\to0$, replacing the Bregman density in Eq.~\eqref{eq:nl-ms-relation} by its second-order Taylor approximation recovers the frozen-Hessian functional~\eqref{eq:TMS} up to the $u$-independent constant $\mathcal F_k[0]$ (with exact equivalence whenever $\Phi_{\rm eq}$ is quadratic).
	
	\begin{remark}[Physical domains and scope]
		Assumption~\eqref{eq:nl-assumptions} is a globalized regularity hypothesis on $\mathbb R^m$. For physical potentials defined on an open convex state domain $\mathcal D\subset\mathbb R^m$ (such as the ideal gas of Sec.~\ref{sec:idealgas}, whose reduced Hessian degenerates at large $(U,V)$ and diverges on $\partial\mathcal D$), the same estimates apply whenever the discrete iterates remain inside a compact convex subset $K\subset\mathcal D$ on which $D^2_e\Phi_{\rm eq}$ is uniformly bounded above and below. Furthermore, Theorem~\ref{thm:nonlinear-entropy} is restricted to the separable ($C=0$) no-flux setting; discrete entropy inequalities for nonseparable mixed Hessians ($C\ne0$) and boundary-driven systems require separate treatment of the coupled operator and boundary entropy fluxes.
	\end{remark}
	
	\section{Worked example: ideal gas and a frozen M\&S block}
	\label{sec:idealgas}
	
	Consider the monatomic ideal-gas entropy in dimensionless logarithmic form,
	\begin{equation}
		S(U,V,N)=Ns_0+\frac32N\ln\!\left(\frac{U}{Nu_*}\right)
		+N\ln\!\left(\frac{V}{Nv_*}\right),
		\label{eq:idealS}
	\end{equation}
	with reference scales $u_*,v_*>0$. The function $S$ is homogeneous of degree one in $E=(U,V,N)$ on the positive octant, where its Hessian $H_S$ satisfies
	\begin{equation}
		H_SE=0,\qquad \rank H_S=2,
		\qquad \ker H_S=\operatorname{span}\{(U,V,N)\}.
		\label{eq:idealEuler}
	\end{equation}
	Fixing the extensive scale by $N=N_0>0$ and using $(U,V)$ as affine section coordinates, the reduced equilibrium block associated with the convex potential $\Phi_{\rm eq}=-S$ is
	\begin{equation}
		T_{\rm red}:=-H_S|_{\delta N=0}
		=\begin{pmatrix}
			\dfrac{3N_0}{2U^2}&0\\[2mm]
			0&\dfrac{N_0}{V^2}
		\end{pmatrix}>0,
		\label{eq:Tideal}
	\end{equation}
	with inverse
	\begin{equation}
		T_{\rm red}^{-1}
		=\begin{pmatrix}
			\dfrac{2U^2}{3N_0}&0\\[2mm]
			0&\dfrac{V^2}{N_0}
		\end{pmatrix}.
		\label{eq:Tidealinv}
	\end{equation}
	
	For two independent cumulative-flow channels in one spatial dimension ($m=2$, $d=1$), prescribe a constant symmetric positive-definite Onsager matrix $L$. Lifting the quadratic process term homogeneously in $(U,V,N)$ at fixed scale-invariant $\psi$ gives the frozen extended potential
	\begin{equation}
		\Phi_{\rm fr}(U,V,N,\psi)
		=-S(U,V,N)+\frac{N}{2N_0\Delta t}\psi^TL^{-1}\psi.
		\label{eq:idealextended}
	\end{equation}
	Fix a reference state $(U_0,V_0,N_0,\psi=0)$ in the regime $S_0:=S(U_0,V_0,N_0)>0$. At this point, $H_{E\psi}=0$, $H_{\psi\psi}=(\Delta t L)^{-1}$, and Euler's identity gives $\chi_E=E\cdot\nabla_E\Phi_{\rm fr}=-S_0$. Choosing $\lambda=-1/S_0$ normalizes $\lambda\chi_E=1$, so the reduced Quevedo matrix (with $T_{\rm red}$ evaluated at $(U_0,V_0,N_0)$) is
	\begin{equation}
		A_c=\operatorname{diag}\!\left(T_{\rm red},(\Delta t L)^{-1}\right),
		\label{eq:idealAc}
	\end{equation}
	and Theorem~\ref{thm:vertical-duality} yields the exact vertical dual
	\begin{equation}
		A_c^{-1}=\operatorname{diag}\!\left(T_{\rm red}^{-1},\Delta t L\right).
		\label{eq:idealAinv}
	\end{equation}
	Moreover, $X=\partial_\psi\Phi_{\rm fr}=\frac{N}{N_0}(\Delta t L)^{-1}\psi$, which reduces on $N=N_0$ to $X=(\Delta t L)^{-1}\psi$; identifying $\psi=\Delta t\,j$ recovers the linear relation $j=LX$ for this separable frozen construction.
	
	Away from $\psi=0$, the radial mixed derivative $\partial_N\partial_\psi\Phi_{\rm fr}=(N_0\Delta t)^{-1}L^{-1}\psi$ becomes nonzero (matching $E^a H_{a\mu}=X_\mu$ in Eq.~\eqref{eq:Eulerblocks}), whereas on the section $N=N_0$ the restricted block $C_H^{\rm red}=\mathsf R_\Sigma^T H_{E\psi}$ still vanishes identically because $L$ is independent of $(U,V)$. A nonzero reduced coupling $C_H^{\rm red}$ arises if $L$ depends on the intensive ratios $(U/N,V/N)$ or if a tilted scale section $\ell(E)$ is chosen, while spatial variation of $\chi_E$ produces the weighted functional of Sec.~\ref{sec:vertical}. Throughout this construction, the equilibrium Hessian and vertical duality are exact, while the Onsager matrix $L$ enters as a prescribed constitutive input.
	
	\section{Numerical validation of the nonlinear entropy-stable scheme}
	\label{sec:C0_numerical_validation}
	
	We now test the nonlinear incremental evolution of Theorem~\ref{thm:nonlinear-entropy} in the separable regime $C=0$. The benchmark examines four properties of the implicit update: relaxation toward homogeneous equilibrium, geometric decay of the relative energy, strict satisfaction of the discrete entropy-production inequality, and spatial mesh-refinement behavior. All plotted curves and tabulated diagnostics are computed directly from the finite-volume solver described below.
	
	\subsection{Nonlinear scalar benchmark and finite-volume discretization}
	\label{subsec:C0_benchmark_setup}
	
	Consider the one-dimensional domain $\Omega_x=(0,1)$ with scalar transport coefficient $L=1$, fixed time step $\Delta t=0.02$, and nonlinear reduced thermodynamic potential
	\begin{equation}
		\Phi_{\rm eq}(e)=\frac12 e^2+\frac12\ln(\cosh e).
		\label{eq:C0_numerical_potential}
	\end{equation}
	The associated thermodynamic force and reduced Hessian are
	\begin{equation}
		I(e)=\Phi_{\rm eq}'(e)=e+\frac12\tanh e,
		\qquad
		\Phi_{\rm eq}''(e)=1+\frac12\operatorname{sech}^2 e,
		\label{eq:C0_numerical_force_hessian}
	\end{equation}
	which satisfy
	\begin{equation}
		1\le\Phi_{\rm eq}''(e)\le\frac32
		\qquad\text{for all }e\in\mathbb R.
		\label{eq:C0_numerical_convexity}
	\end{equation}
	Assumptions~\eqref{eq:nl-assumptions}--\eqref{eq:nl-ellipticity} therefore hold globally with $\alpha=1$, $\beta=3/2$, and $c_L=C_L=1$. We prescribe the zero-mean initial datum
	\begin{equation}
		e_0(x)=\cos(\pi x),
		\qquad x\in(0,1),
		\label{eq:C0_numerical_initial_data}
	\end{equation}
	together with homogeneous no-flux boundary conditions $\partial_x I(e)(0,t)=\partial_x I(e)(1,t)=0$. Conservation of the spatial mean fixes the homogeneous equilibrium at $e_{\rm eq}(x)=0$ and $I_{\rm eq}=0$. Since $\Phi_{\rm eq}(0)=\Phi_{\rm eq}'(0)=0$, the relative energy~\eqref{eq:nl-rel-energy} reduces to $\int_0^1\Phi_{\rm eq}(e)\,\dd x$.
	
	On a uniform cell-centred finite-volume grid with $N$ cells (denoting the spatial cell count throughout this section, distinct from the total coordinate dimension $N=n+s$ in Secs.~\ref{sec:contact}--\ref{sec:vertical}), let $h=1/N$ and $x_i=\bigl(i-\tfrac12\bigr)h$ for $i=1,\ldots,N$, with initial cell values $e_i^0=\cos(\pi x_i)$. Using the conservative discrete Neumann Laplacian
	\begin{equation}
		\Delta_h=\frac{1}{h^2}
		\begin{pmatrix}
			-1&1&0&\cdots&0\\
			1&-2&1&\ddots&\vdots\\
			0&1&-2&\ddots&0\\
			\vdots&\ddots&\ddots&-2&1\\
			0&\cdots&0&1&-1
		\end{pmatrix},
		\label{eq:C0_fv_neumann_laplacian}
	\end{equation}
	which enforces zero flux across both boundary faces, the fully implicit nonlinear update takes the form
	\begin{equation}
		\boxed{
			\mathbf e^{k+1}-\mathbf e^k
			=\Delta t\,\Delta_h\mathbf I(\mathbf e^{k+1}),
			\qquad
			I_i^{k+1}=e_i^{k+1}+\frac12\tanh(e_i^{k+1}),
		}
		\label{eq:C0_fv_implicit_scheme}
	\end{equation}
	with $\mathbf I$ evaluated componentwise. At each time step, the nonlinear algebraic system is solved by a damped Newton method with residual tolerance $10^{-12}$ and backtracking line search; convergence is attained in at most three Newton iterations per step on the three principal grids ($N=40,80,160$) and at most seven iterations on the finest comparison grid ($N=320$). The principal evolution run uses $N=80$ over $20$ time steps up to $t=20\Delta t=0.40$, and the mesh-refinement study uses $N=40,80,160$ together with $N=320$ as the finest comparison grid for the inter-grid difference at $N=160$.
	
	Define the discrete relative energy, discrete entropy, $L_h^2$ state norm, and spatial mean by
	\begin{equation}
		\mathcal E_h^k:=h\sum_{i=1}^N\Phi_{\rm eq}(e_i^k),
		\qquad
		S_h^k:=-\mathcal E_h^k,
		\qquad
		\|\mathbf e^k\|_{L_h^2}:=\left(h\sum_{i=1}^N|e_i^k|^2\right)^{1/2},
		\qquad
		\overline e_h^k:=h\sum_{i=1}^N e_i^k.
		\label{eq:C0_discrete_observables}
	\end{equation}
	
	\subsection{Relaxation toward equilibrium and relative-energy decay}
	\label{subsec:C0_relaxation_results}
	
\begin{figure}[ht]
		\centering
		\includegraphics[width=\linewidth]{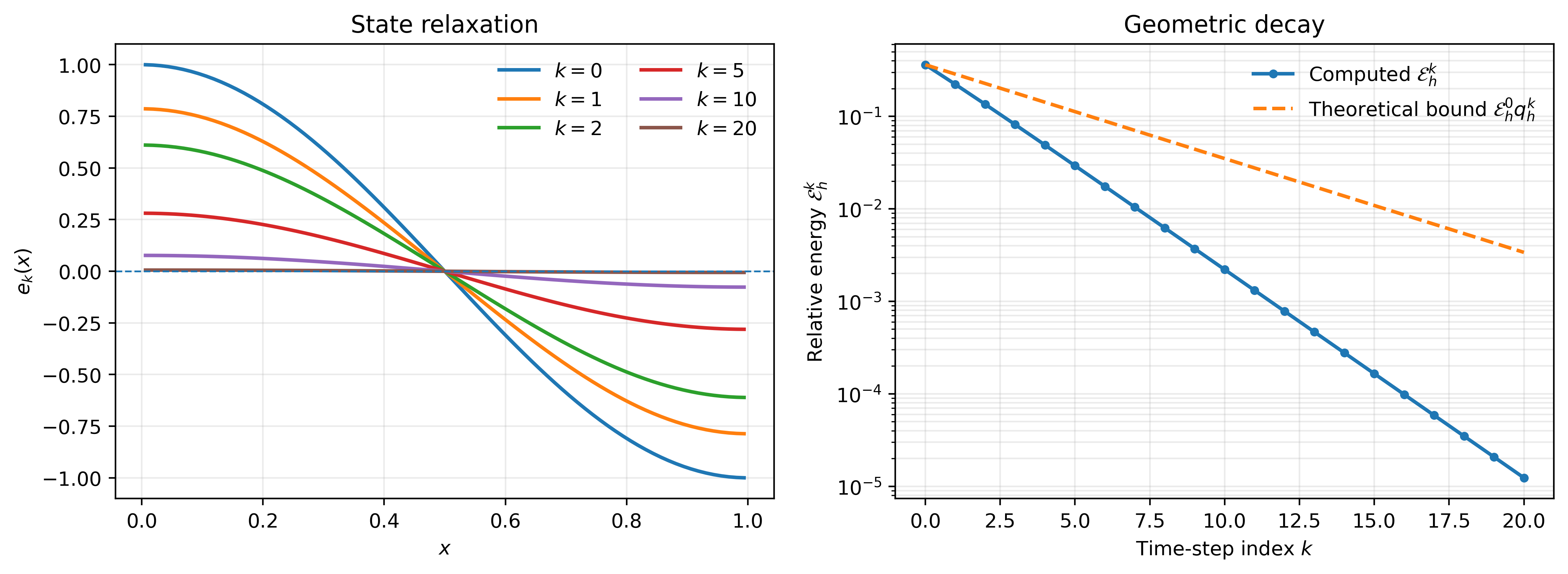}
		\caption{Numerical relaxation for the nonlinear scalar benchmark on the $N=80$ cell-centred finite-volume grid. Left: state profiles at selected time steps. Right: computed relative energy and the theoretical discrete geometric-decay bound $\mathcal E_h^0 q_h^k$.}
		\label{fig:C0_state_energy}
	\end{figure}

	Figure~\ref{fig:C0_state_energy} (left) shows the cell-centred state profiles at selected time steps on the $N=80$ grid: the initial cosine mode progressively flattens toward the zero-mean homogeneous equilibrium $e_{\rm eq}=0$, reflecting exact conservation of the total extensive state. The corresponding relative-energy history is shown in Fig.~\ref{fig:C0_state_energy} (right), where $\mathcal E_h^k$ decreases monotonically across all $20$ updates.
	
	For the conservative Neumann Laplacian~\eqref{eq:C0_fv_neumann_laplacian}, the smallest nonzero eigenvalue of $-\Delta_h$ is $4N^2\sin^2\bigl(\pi/(2N)\bigr)$, yielding the sharp discrete Poincar\'e--Wirtinger constant
	\begin{equation}
		C_{P,h}=\frac{1}{2N\sin\!\left(\frac{\pi}{2N}\right)}.
		\label{eq:C0_discrete_poincare_constant}
	\end{equation}
	In the scalar setting ($m=1$), the mean value theorem and $\Phi_{\rm eq}''\ge\alpha$ give $|I_{i+1}^{k+1}-I_i^{k+1}|\ge\alpha|e_{i+1}^{k+1}-e_i^{k+1}|$ on every interior face, so repeating Step~4 of Theorem~\ref{thm:nonlinear-entropy} at the discrete level yields the geometric bound
	\begin{equation}
		\mathcal E_h^k\le\mathcal E_h^0\,q_h^k,
		\qquad
		q_h:=\frac{1}{1+\lambda_{0,h}\Delta t},
		\qquad
		\lambda_{0,h}:=\frac{2c_L\alpha^2}{\beta C_{P,h}^2}.
		\label{eq:C0_discrete_energy_bound}
	\end{equation}
	For $N=80$, this gives $C_{P,h}=0.3183303402$, $\lambda_{0,h}=13.1577814917$, and $q_h=0.7916680862$. At the final time $t=0.40$,
	\begin{equation}
		\frac{\mathcal E_h^{20}}{\mathcal E_h^0}=3.4111247\times10^{-5},
		\qquad
		q_h^{20}=9.3511012\times10^{-3},
		\label{eq:C0_final_ratio}
	\end{equation}
	so the numerical decay remains well below the conservative theoretical upper bound (the local stiffness approaches $\Phi_{\rm eq}''(0)=3/2$ as $e\to0$, while Eq.~\eqref{eq:C0_discrete_energy_bound} also discards the positive Bregman remainder). Selected time-step diagnostics are listed in Table~\ref{tab:C0_time_evolution}.
	
	\begin{table}[ht]
		\centering
		\small
		\begin{tabular}{rcccc}
			\toprule
			$k$ & $\|\mathbf e^k\|_{L_h^2}$ & $\mathcal E_h^k$ & $S_h^k$ & $t_k$\\
			\midrule
			0  & 0.70710678 & $3.62130900\times10^{-1}$ & $-3.62130900\times10^{-1}$ & 0.00\\
			1  & 0.55095822 & $2.22519236\times10^{-1}$ & $-2.22519236\times10^{-1}$ & 0.02\\
			2  & 0.42778761 & $1.35289878\times10^{-1}$ & $-1.35289878\times10^{-1}$ & 0.04\\
			5  & 0.19803055 & $2.93171708\times10^{-2}$ & $-2.93171708\times10^{-2}$ & 0.10\\
			10 & 0.05426227 & $2.20775384\times10^{-3}$ & $-2.20775384\times10^{-3}$ & 0.20\\
			20 & 0.00405837 & $1.23527366\times10^{-5}$ & $-1.23527366\times10^{-5}$ & 0.40\\
			\bottomrule
		\end{tabular}
		\caption{Selected time-step values for the nonlinear $C=0$ benchmark on the $N=80$ grid ($\Delta t=0.02$).}
		\label{tab:C0_time_evolution}
	\end{table}
	
	\subsection{Discrete entropy-production verification}
	\label{subsec:C0_entropy_results}
	
\begin{figure}[ht]
		\centering
		\includegraphics[width=0.78\linewidth]{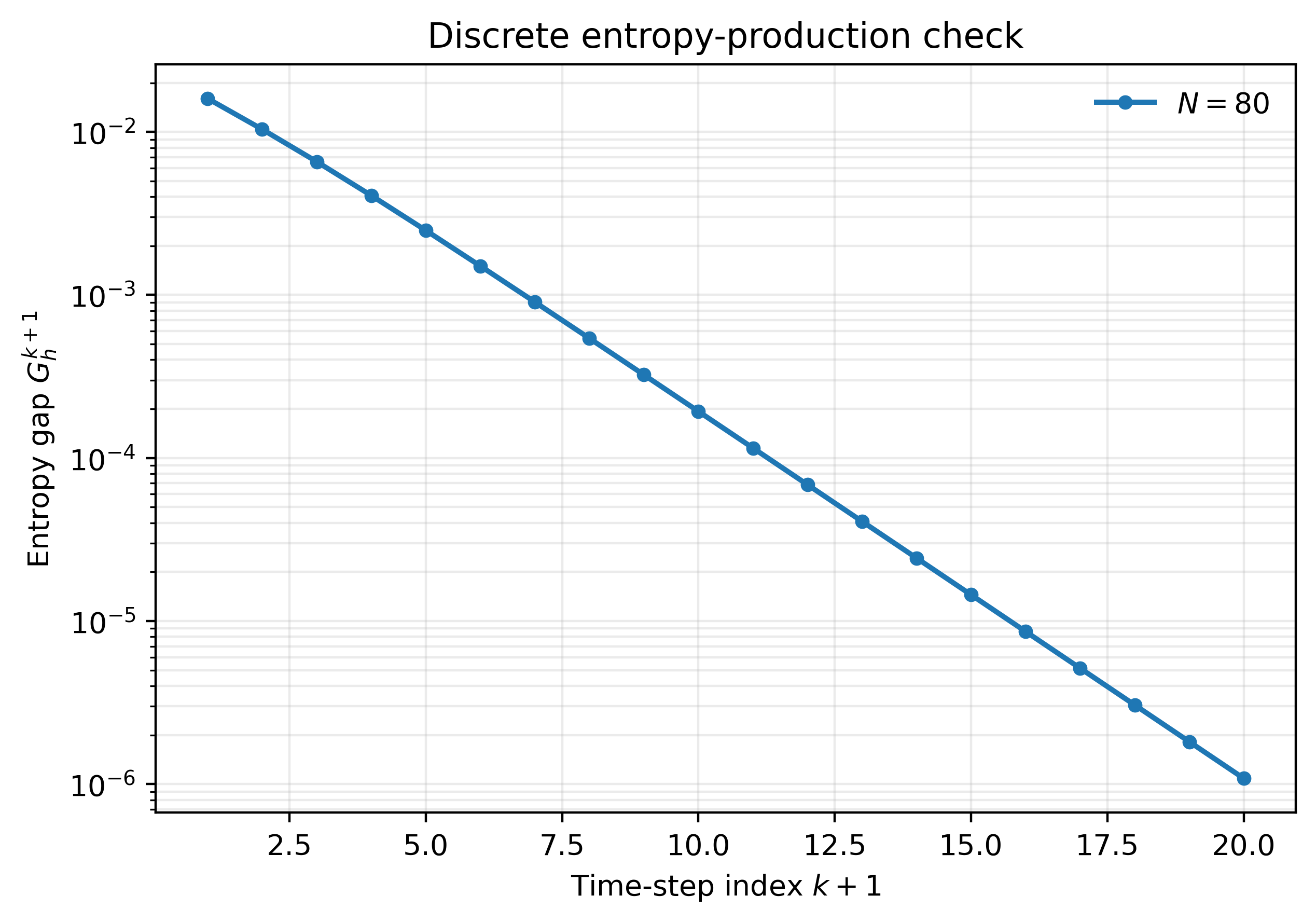}
		\caption{Discrete entropy-production gap $G_h^{k+1}=S_h^{k+1}-S_h^k-\Delta t\,\mathcal D_h^{k+1}$ at each update on the $N=80$ grid. The gap remains strictly positive throughout the $20$ computed updates; summary checks for $N=40,80,160$ appear in Table~\ref{tab:C0_entropy_mesh}.}
		\label{fig:C0_entropy_gap}
	\end{figure}

	Define the discrete dissipation and step entropy gap by
	\begin{equation}
		\mathcal D_h^{k+1}:=\frac{1}{h}\sum_{i=1}^{N-1}\bigl(I_{i+1}^{k+1}-I_i^{k+1}\bigr)^2,
		\qquad
		G_h^{k+1}:=S_h^{k+1}-S_h^k-\Delta t\,\mathcal D_h^{k+1}.
		\label{eq:C0_discrete_dissipation_gap}
	\end{equation}
	The conservative Neumann Laplacian obeys the discrete summation-by-parts identity
	\begin{equation}
		h\,\mathbf v^T\Delta_h\mathbf w
		=-\frac{1}{h}\sum_{i=1}^{N-1}(v_{i+1}-v_i)(w_{i+1}-w_i),
		\label{eq:C0_discrete_summation_by_parts}
	\end{equation}
	which gives $h\,(\mathbf I^{k+1})^T\Delta_h\mathbf I^{k+1}=-\mathcal D_h^{k+1}$. Taking the discrete inner product of Eq.~\eqref{eq:C0_fv_implicit_scheme} with $\mathbf I^{k+1}$ and applying cellwise convexity of $\Phi_{\rm eq}$ yields the fully discrete entropy-production inequality
	\begin{equation}
		\boxed{
			S_h^{k+1}-S_h^k
			=\Delta t\,\mathcal D_h^{k+1}
			+h\sum_{i=1}^N D_{\Phi_{\rm eq}}(e_i^k\,\|\,e_i^{k+1})
			\ge\Delta t\,\mathcal D_h^{k+1}\ge0.
		}
		\label{eq:C0_discrete_entropy_inequality}
	\end{equation}
	To check Eq.~\eqref{eq:C0_discrete_entropy_inequality} quantitatively, we also track the normalized gap
	\begin{equation}
		\widehat G_h^{k+1}
		:=\frac{G_h^{k+1}}{\max\bigl\{|S_h^{k+1}-S_h^k|,\,\Delta t\,\mathcal D_h^{k+1},\,10^{-14}\bigr\}}.
		\label{eq:C0_normalized_entropy_gap}
	\end{equation}
	Table~\ref{tab:C0_entropy_mesh} reports the minimum gap, minimum normalized gap, violation count, and maximum absolute spatial mean over all $20$ updates on $N=40,80,160$, and Fig.~\ref{fig:C0_entropy_gap} displays $G_h^{k+1}$ across the $N=80$ evolution. No negative gap occurs on any grid, and the spatial mean remains conserved to floating-point roundoff (at most $6.22\times10^{-16}$, growing mildly with $N$ through linear-system roundoff).
	
	\begin{table}[ht]
		\centering
		\small
		\begin{tabular}{rcccc}
			\toprule
			$N$ & $\min_k G_h^{k+1}$ & $\min_k\widehat G_h^{k+1}$ & Violating updates & $\max_k|\overline e_h^k|$\\
			\midrule
			40  & $1.08563817\times10^{-6}$ & 0.1146653 & 0 & $1.235\times10^{-16}$\\
			80  & $1.08264839\times10^{-6}$ & 0.1147058 & 0 & $2.703\times10^{-16}$\\
			160 & $1.08190210\times10^{-6}$ & 0.1147159 & 0 & $6.217\times10^{-16}$\\
			\bottomrule
		\end{tabular}
		\caption{Discrete entropy-production diagnostics and mean conservation over $20$ implicit updates on the three principal grids.}
		\label{tab:C0_entropy_mesh}
	\end{table}
	
	\subsection{Spatial mesh-refinement study}
	\label{subsec:C0_mesh_results}
	
	Table~\ref{tab:C0_mesh_final_values} lists the final-time state norms and relative energies at $t=0.40$ for $N=40,80,160,320$. The relative change in $\mathcal E_h^{20}$ decreases from $0.354\%$ between $N=40$ and $N=80$ to $0.0883\%$ between $N=80$ and $N=160$, consistent with a factor-of-four reduction.
	
	\begin{table}[ht]
		\centering
		\small
		\begin{tabular}{rccc}
			\toprule
			$N$ & $h$ & $\|\mathbf e^{20}\|_{L_h^2}$ & $\mathcal E_h^{20}$\\
			\midrule
			40  & 0.02500  & $4.06553354\times10^{-3}$ & $1.23964052\times10^{-5}$\\
			80  & 0.01250  & $4.05836644\times10^{-3}$ & $1.23527366\times10^{-5}$\\
			160 & 0.00625  & $4.05657639\times10^{-3}$ & $1.23418421\times10^{-5}$\\
			320 & 0.003125 & $4.05612899\times10^{-3}$ & $1.23391198\times10^{-5}$\\
			\bottomrule
		\end{tabular}
		\caption{Final-time state norm and relative energy for the mesh-refinement runs at $t=0.40$.}
		\label{tab:C0_mesh_final_values}
	\end{table}
	
\begin{figure}[ht]
		\centering
		\includegraphics[width=0.78\linewidth]{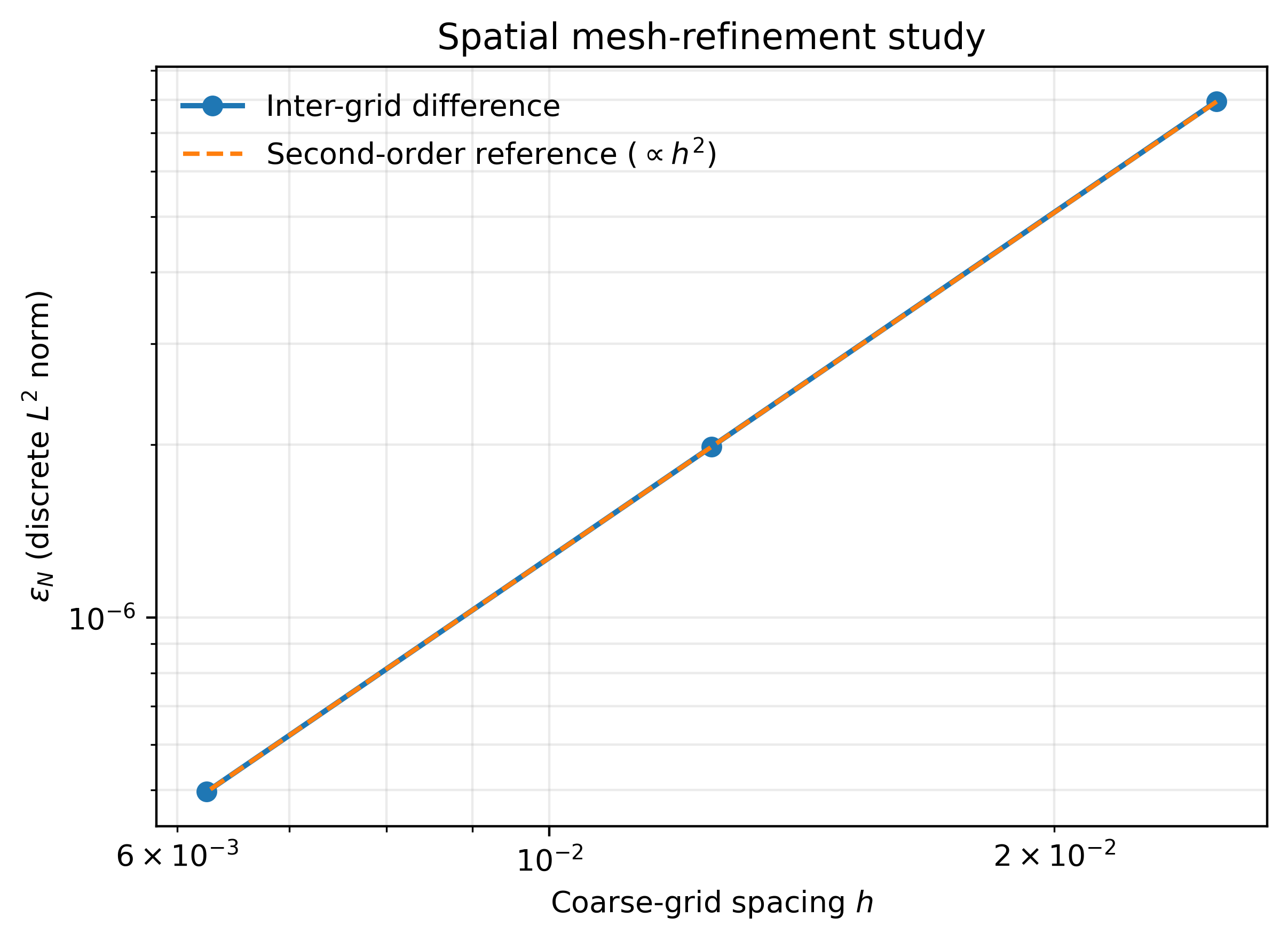}
		\caption{Spatial mesh-refinement study based on inter-grid differences between successive cell-centred finite-volume solutions at $t=0.40$. The dashed line is a second-order reference proportional to $h^2$, and the observed orders are $p_{40}=2.0013$ and $p_{80}=2.0003$.}
		\label{fig:C0_mesh_convergence}
	\end{figure}

	Denoting by $\mathbf e_N^{20}$ the cell-centred solution on grid $N$ at $t=0.40$, we restrict each fine-grid solution to the next coarser nested grid by pairwise cell averaging,
	\begin{equation}
		(R_N^{2N}\mathbf e_{2N}^{20})_i:=\frac12\bigl(e_{2i-1,2N}^{20}+e_{2i,2N}^{20}\bigr),
		\qquad i=1,\ldots,N,
		\label{eq:C0_fv_restriction}
	\end{equation}
	and compute the inter-grid difference and observed spatial order
	\begin{equation}
		\varepsilon_N:=\left(h\sum_{i=1}^N\left|e_{i,N}^{20}-(R_N^{2N}\mathbf e_{2N}^{20})_i\right|^2\right)^{1/2},
		\qquad
		p_N:=\log_2\!\left(\frac{\varepsilon_N}{\varepsilon_{2N}}\right).
		\label{eq:C0_intergrid_error}
	\end{equation}
	The computed differences are
	\begin{equation}
		\varepsilon_{40}=7.94939366\times10^{-6},
		\qquad
		\varepsilon_{80}=1.98553815\times10^{-6},
		\qquad
		\varepsilon_{160}=4.96271456\times10^{-7},
		\label{eq:C0_intergrid_values}
	\end{equation}
	giving observed spatial orders
	\begin{equation}
		p_{40}=2.00131475,
		\qquad
		p_{80}=2.00032870,
		\label{eq:C0_observed_orders}
	\end{equation}
	where $N=320$ supplies the fine-grid reference required for $\varepsilon_{160}$. Figure~\ref{fig:C0_mesh_convergence} compares these inter-grid differences against a second-order $O(h^2)$ reference slope.
	
	\subsection{Discussion and scope}
	\label{subsec:C0_numerical_discussion}
	
	These finite-volume tests confirm the analytical properties of Theorem~\ref{thm:nonlinear-entropy} on a concrete nonlinear potential: equilibrium relaxation, monotonic relative-energy decay below the discrete geometric bound, roundoff-level conservation of the spatial mean, and strict positivity of the discrete entropy-production gap across every step and grid. At the discrete level, the entropy inequality follows directly from summation by parts~\eqref{eq:C0_discrete_summation_by_parts} and cellwise convexity, with the numerical gap diagnostics providing an independent verification of the implementation. Because Eq.~\eqref{eq:C0_intergrid_error} measures inter-grid differences at fixed $\Delta t$ rather than errors against a closed-form exact solution, it provides numerical evidence consistent with second-order spatial convergence rather than a formal convergence proof. Likewise, this scalar benchmark does not address temporal refinement, material-specific calibration, or the nonseparable coupled case $C\ne0$, which is tested next.
	
	\FloatBarrier
	\section{Nonseparable two-channel benchmark}
	\label{sec:nonsep}
	
	To test the coupled operator of Sec.~\ref{sec:vertical} on a concrete homogeneous potential with $C_H^{\rm red}\ne0$, we construct a synthetic two-channel benchmark ($m=2$, $d=1$). Let $E=(U_1,U_2,N)$ with $U=(U_1,U_2)^T$ and $N>0$, set $e=U/N\in\mathbb R^2$, and define on the reduced scale section
	\begin{equation}
		\overline\Phi(e,\psi)=e^Te+e^TC\psi+\psi^T\psi,
		\qquad C=\gamma\mathsf R,\quad
		\mathsf R=\begin{pmatrix}0&1\\-1&0\end{pmatrix},\quad \gamma=0.4.
		\label{eq:nonsepPotentialReduced}
	\end{equation}
	Its degree-one homogeneous lift,
	\begin{equation}
		\Phi(U,N,\psi)=N\,\overline\Phi(U/N,\psi)
		=\frac{U^TU}{N}+U^TC\psi+N\psi^T\psi,
		\label{eq:nonsepPotentialHom}
	\end{equation}
	satisfies $\Phi(tU,tN,\psi)=t\Phi(U,N,\psi)$ at fixed scale-invariant $\psi$. On the section $N=N_0=1$, at the reference point $e_0=(1,0)^T$, $\psi_0=0$, the conjugate transport affinity is nonzero:
	\begin{equation}
		X_0=\partial_\psi\overline\Phi(e_0,0)=C^Te_0=(0,0.4)^T\ne0.
		\label{eq:nonsepXref}
	\end{equation}
	In agreement with Eq.~\eqref{eq:fullradial}, retaining a mixed Hessian block implies that vanishing accumulated flow ($\psi_0=0$) leaves a residual affinity $X_0\ne0$, so $(e_0,\psi_0)$ represents a driven reference state rather than a zero-current equilibrium. In contrast to the separable ideal-gas construction of Sec.~\ref{sec:idealgas}, no closure $j=LX$ is imposed here; instead, $j(z)$ is prescribed independently to test the coupled variational operator.
	
	Here $\Phi$ is prescribed directly as a positive convex generating potential (with corresponding concave entropy $S=-\Phi$), so at $(e_0,N_0=1,\psi_0=0)$ Euler's identity gives $\chi_E=\Phi=1>0$. Choosing $\lambda=1$ therefore gives $\lambda\chi_E=1$ and $A_c=H_{\rm red}>0$, consistently with the sign conventions of Secs.~\ref{sec:reduction} and~\ref{sec:vertical}; restricting to the fixed-scale section $N=1$ via $\mathsf R_\Sigma=(I_2,0)^T$ yields the frozen reduced matrix
	\begin{equation}
		A_c=\lambda\chi_EH_{\rm red}
		=\begin{pmatrix}2I_2&0.4\mathsf R\\-0.4\mathsf R&2I_2\end{pmatrix},
		\qquad C_H^{\rm red}=\mathsf R_\Sigma^T H_{E\psi}=0.4\mathsf R\ne0,
		\label{eq:nonsepNumericA}
	\end{equation}
	which coincides with the affine Hessian of Eq.~\eqref{eq:nonsepPotentialReduced} (whereas the unreduced $H_{E\psi}$ has three rows). The eigenvalues of $A_c$ are $(1.6,1.6,2.4,2.4)$, confirming symmetry and strict positive definiteness. Because the lower-left block is $C^T=-0.4\mathsf R$, the full Hessian remains symmetric; the skew form of $C$ ensures via Sec.~\ref{sec:vertical} that the mixed coupling survives in the interior Euler--Lagrange equation. Setting $\Delta t=0.1$ and $D=2I_2=(\Delta t L)^{-1}$ corresponds to $L=5I_2$, and direct block inversion with Schur complement $\mathsf S=1.92I_2$ gives
	\begin{equation}
		A_c^{-1}=\begin{pmatrix}
			\frac{25}{48}I_2&-\frac5{48}\mathsf R\\[1mm]
			\frac5{48}\mathsf R&\frac{25}{48}I_2
		\end{pmatrix}.
		\label{eq:nonsepNumericInverse}
	\end{equation}
	
	Holding $A_c$ (both $H_{\rm red}$ and the Euler prefactor $\chi_E$, which would otherwise vary with the state) frozen at this reference point on the spatial interval $z\in(0,1)$, write $\mathcal Bu=(u,-u')$ for $u=(u_1,u_2)^T$ and prescribe the reference current
	\begin{equation}
		j(z)=\binom{\sin(\pi z)}{0.35\cos(2\pi z)}.
		\label{eq:nonsepDrive}
	\end{equation}
	The coupled functional~\eqref{eq:nonsepFunctional} then becomes
	\begin{equation}
		\boxed{
			\mathcal T_C[u]=\int_0^1\left[
			\frac{25}{96}(|u|^2+|u'|^2)
			+\frac5{48}u^T\mathsf Ru'
			-0.1\,j^Tu'
			\right]\dd z,
		}
		\label{eq:nonsepNumericFunctional}
	\end{equation}
	with dual momentum components
	\begin{equation}
		p_E=\frac{25}{48}u+\frac5{48}\mathsf Ru',
		\qquad
		p_\psi=\frac5{48}\mathsf Ru-\frac{25}{48}u'.
		\label{eq:nonsepNumericP}
	\end{equation}
	The skew pairing $u^T\mathsf Ru'=u_1u_2'-u_2u_1'$ is not a total derivative and produces the gyroscopic first-order term in the strong Euler--Lagrange system~\eqref{eq:nonsepStrong},
	\begin{equation}
		\boxed{
			u-u''+0.4\mathsf Ru'+0.192j'=0,
			\qquad z\in(0,1).
		}
		\label{eq:nonsepNumericBVP}
	\end{equation}
	Since $A_c^{-1}>0$, the quadratic part is coercive on all of $H^1(0,1;\mathbb R^2)$ as well as on $H^1_0(0,1;\mathbb R^2)$. With $D=2I_2$, $\Delta t=0.1$, and Eq.~\eqref{eq:nonsepDrive}, one finds $\int_0^1j^TDj\,\dd z=1.1225$, so Corollary~\ref{cor:projectionbound} yields the universal a priori bound
	\begin{equation}
		-5.6125\times10^{-3}\leq\min_{\mathscr U}\mathcal T_C\leq0
		\label{eq:nonsepUniversalBound}
	\end{equation}
	for every closed subspace $\mathscr U\subseteq H^1(0,1;\mathbb R^2)$.
	
	\subsection{Homogeneous Dirichlet benchmark}
	
\begin{figure}[ht]
		\centering
		\includegraphics[width=0.72\linewidth]{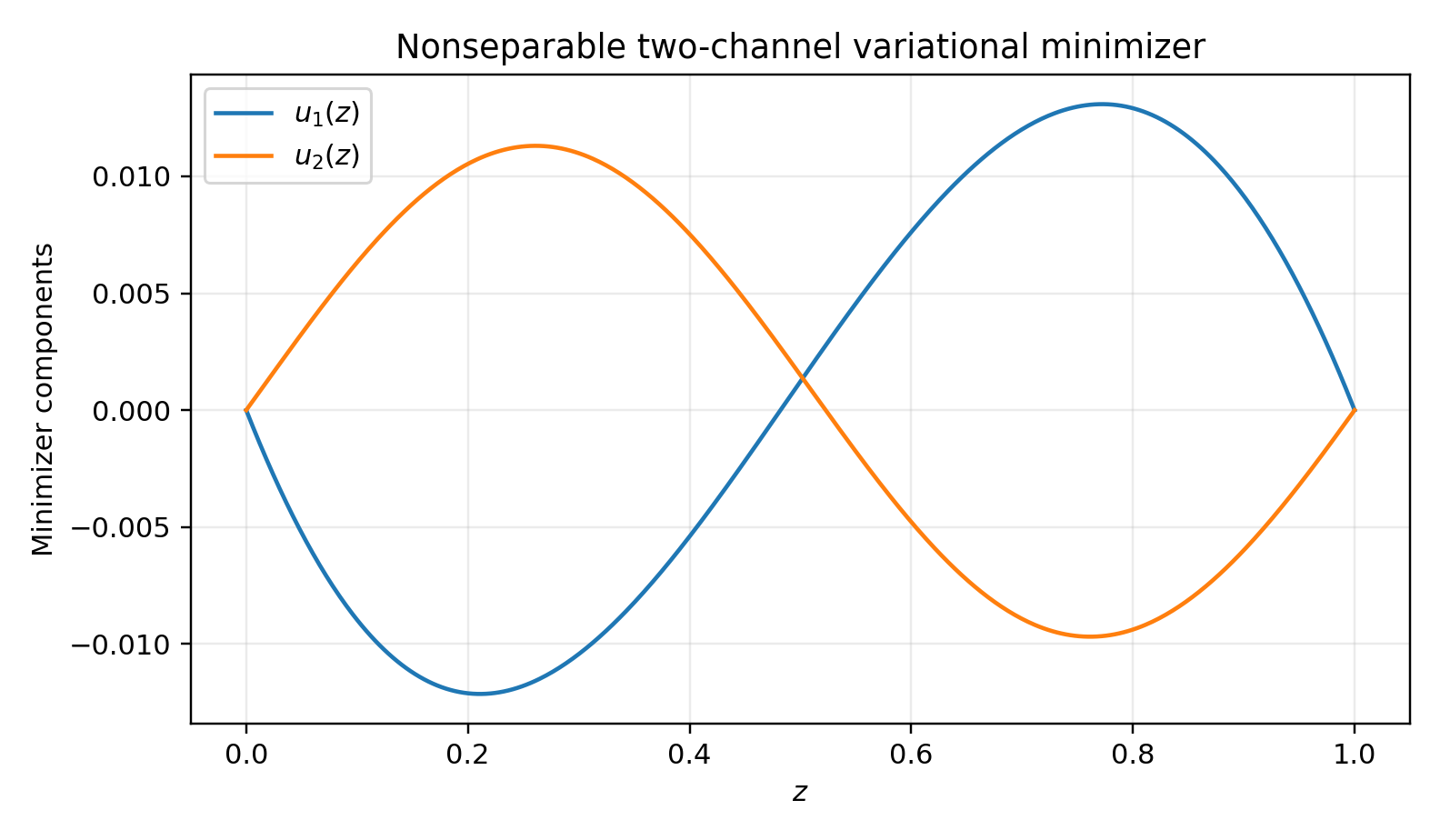}
		\caption{The two components of the nonseparable Dirichlet variational minimizer.}
		\label{fig:nonsepsol}
	\end{figure}

\begin{figure}[ht]
		\centering
		\includegraphics[width=0.72\linewidth]{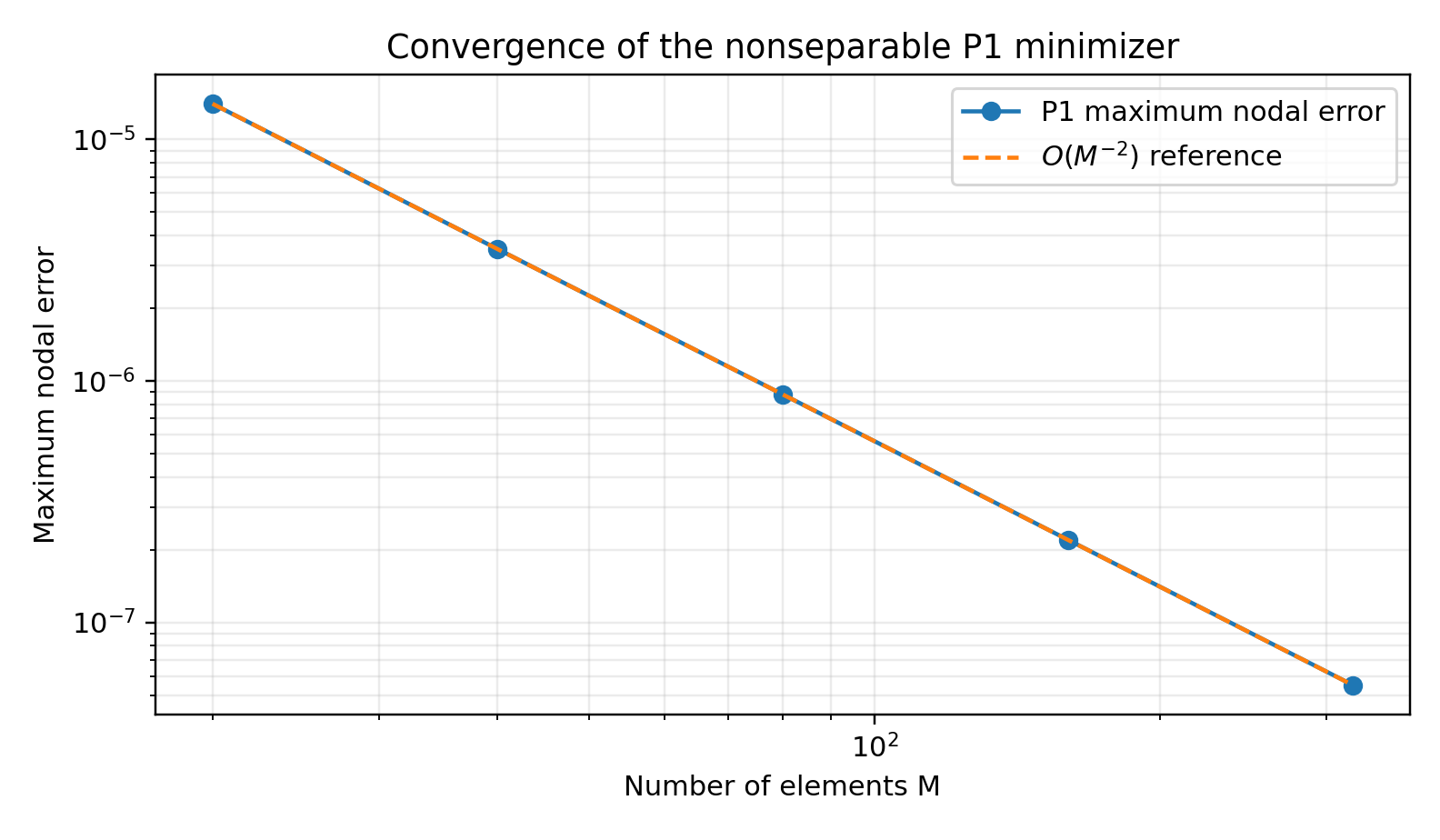}
		\caption{Second-order convergence of the P1 approximation under mesh refinement.}
		\label{fig:nonsepconv}
	\end{figure}

	Imposing homogeneous Dirichlet conditions $u(0)=u(1)=0$ restricts minimization to $\mathscr U=H^1_0(0,1;\mathbb R^2)$. We solved Eq.~\eqref{eq:nonsepNumericBVP} with $u(0)=u(1)=0$ independently using a high-accuracy collocation BVP solver and a P1 finite-element minimization of Eq.~\eqref{eq:nonsepNumericFunctional}. The accompanying \texttt{rebuild\_benchmark.py} script generates both figures directly from the collocation solution and P1 mesh-refinement data, and writes the convergence table and orthogonality/energy diagnostics included in the ancillary files. The collocation reference energy is $-1.466389195685815\times10^{-3}$, whose magnitude equals $0.2613$ times the lower bound~\eqref{eq:nonsepUniversalBound}. Table~\ref{tab:nonsepconv} lists the maximum nodal error and energy error relative to this reference; both decay at the expected second-order $O(M^{-2})$ rate for smooth solutions discretized with P1 elements (consistent with the Galerkin energy identity $\mathcal T_C[u_h]-\mathcal T_C[u_*]=\tfrac12\|\mathcal K_A(u_h-u_*)\|_A^2$). Figures~\ref{fig:nonsepsol} and~\ref{fig:nonsepconv} display the computed solution components and nodal convergence, respectively.
	
	\begin{table}[ht]
		\centering
		\small
		\begin{tabular}{rccc}
			\toprule
			Elements $M$ & Maximum nodal error & Energy error & Observed nodal order\\
			\midrule
			20  & $1.40669\times10^{-5}$ & $1.42144\times10^{-5}$ & --\\
			40  & $3.51831\times10^{-6}$ & $3.55755\times10^{-6}$ & 1.9993\\
			80  & $8.79795\times10^{-7}$ & $8.89635\times10^{-7}$ & 1.9996\\
			160 & $2.19951\times10^{-7}$ & $2.22424\times10^{-7}$ & 2.0000\\
			320 & $5.49892\times10^{-8}$ & $5.56070\times10^{-8}$ & 2.0000\\
			\bottomrule
		\end{tabular}
		\caption{P1 finite-element convergence for the homogeneous Dirichlet two-channel benchmark.}
		\label{tab:nonsepconv}
	\end{table}
	
	To verify the projection characterization of Proposition~\ref{prop:projMS} independently of the finite-element Galerkin equations, we test orthogonality directly on the collocation solution $u_*$ using the ten Fourier basis functions $\varphi_{k,a}(z)=\sin(k\pi z)\,e_a$ ($k=1,\ldots,5$, $a=1,2$). Composite eight-point Gauss--Legendre quadrature on each collocation subinterval gives
	\begin{equation*}
		\max_{1\leq k\leq5,\,a\in\{1,2\}}
		\left|\left\langle\mathcal K_A\varphi_{k,a},\mathcal K_Au_*+w_{\rm free}\right\rangle_A\right|
		=5.55\times10^{-17}.
	\end{equation*}
	Independent composite integrations of the functional and the process norm (using eight- and sixteen-point Gauss--Legendre rules per subinterval, respectively) yield
	\begin{align*}
		\mathcal T_C[u_*]&=-1.4663891956858146\times10^{-3},\\
		\|\mathcal K_Au_*\|_A^2&=2.9327783913716291\times10^{-3},\\
		-\frac12\|\mathcal K_Au_*\|_A^2&=-1.4663891956858146\times10^{-3},
	\end{align*}
	agreeing to IEEE-754 double-precision roundoff (zero floating-point discrepancy). Refining the orthogonality quadrature from GL4 to GL8 shifts the maximum residual by at most $2.8\times10^{-17}$, and doubling the order in either energy integral (GL8 to GL16, and GL16 to GL32) leaves both values unchanged in double precision.
	
	\subsection{Pure natural Neumann benchmark and global conservation}
	
	To test Remark~\ref{rem:neumann} with the same parameters, we next minimize Eq.~\eqref{eq:nonsepNumericFunctional} over the unconstrained space $\mathscr U=H^1(0,1;\mathbb R^2)$. From Eqs.~\eqref{eq:nonsepWeak} and~\eqref{eq:nonsepNumericP}, the natural zero-updated-flux condition $p_\psi+\Delta t\,j=0$ at $z\in\{0,1\}$ takes the coupled Robin-type form
	\begin{equation}
		\boxed{
			u'(z)-0.2\mathsf Ru(z)=0.192\,j(z),
			\qquad z\in\{0,1\},
		}
		\label{eq:nonsepNumericNeumannBC}
	\end{equation}
	driven at the endpoints by $j_2(0)=j_2(1)=0.35$. Because $p_\psi$ in Eq.~\eqref{eq:nonsepNumericP} mixes $u$ and $u'$ through the off-diagonal block of $A_c^{-1}$, the generalized zero-updated-flux condition $(p_\psi+\Delta t\,j)\mathbf n=0$ naturally couples boundary states and gradients into Eq.~\eqref{eq:nonsepNumericNeumannBC} (reducing to the insulated flux condition $(j+\delta j)\mathbf n=0$ when $C=0$). Moreover, testing Eq.~\eqref{eq:nonsepWeak} with the constant vectors $v=e_a\in H^1(0,1;\mathbb R^2)$ implies exact global conservation, $\int_0^1 p_E\,\dd z=0$, at both the continuum and discrete P1 levels.
	
	Equations~\eqref{eq:nonsepNumericBVP} and~\eqref{eq:nonsepNumericNeumannBC} were solved independently by collocation (\texttt{rebuild\_benchmark.py -{}-with-neumann}) and by unconstrained P1 finite-element minimization with all $2(M+1)$ nodal degrees of freedom free. On every mesh, the assembled symmetric stiffness matrix remains strictly positive definite without Dirichlet constraints, reflecting coercivity on $H^1$ without Poincar\'e's inequality. The collocation minimizer attains nonzero boundary values $u_*^{\rm N}(0)\approx(-0.05879,0.01973)^T$ and $u_*^{\rm N}(1)\approx(0.05695,0.02121)^T$, with independently integrated energies
	\begin{equation*}
		\mathcal T_C[u_*^{\rm N}]=-5.091572212404348\times10^{-3},
		\qquad
		-\frac12\|\mathcal K_Au_*^{\rm N}\|_A^2=-5.091572212404341\times10^{-3},
	\end{equation*}
	differing by $6.9\times10^{-18}$. In agreement with $H^1_0\subset H^1$ and Eq.~\eqref{eq:nonsepUniversalBound}, the two minima obey the strict projection hierarchy
	\begin{equation*}
		-5.6125\times10^{-3}
		\leq \min_{H^1}\mathcal T_C=-5.0915722\times10^{-3}
		< \min_{H^1_0}\mathcal T_C=-1.4663892\times10^{-3}
		\leq 0,
	\end{equation*}
	where the unconstrained minimizer reaches $90.72\%$ of the a priori bound (versus $26.13\%$ in the Dirichlet case). Evaluating projection orthogonality on the collocation solution against the twelve cosine modes $\varphi_{k,a}(z)=\cos(k\pi z)\,e_a$ ($k=0,\ldots,5$, $a=1,2$, including the constant modes $k=0$) yields a maximum residual of $3.18\times10^{-16}$. Denoting the discrete equilibrium momentum by $p_{E,h}:=\frac{25}{48}u_h+\frac{5}{48}\mathsf Ru_h'$, Table~\ref{tab:nonsepneumann} confirms exact second-order P1 convergence and discrete global conservation to floating-point roundoff across all meshes (growing mildly with $M$ through stiffness-matrix conditioning).
	
	\begin{table}[ht]
		\centering
		\small
		\begin{tabular}{rcccc}
			\toprule
			Elements $M$ & Maximum nodal error & Energy error & Observed nodal order & $\max_a\left|\int_0^1 p_{E,h,a}\,\dd z\right|$\\
			\midrule
			20  & $2.32896\times10^{-5}$ & $1.29316\times10^{-5}$ & -- & $1.19\times10^{-15}$\\
			40  & $5.82256\times10^{-6}$ & $3.23660\times10^{-6}$ & 2.0000 & $3.58\times10^{-15}$\\
			80  & $1.45565\times10^{-6}$ & $8.09381\times10^{-7}$ & 2.0000 & $8.80\times10^{-15}$\\
			160 & $3.63914\times10^{-7}$ & $2.02360\times10^{-7}$ & 2.0000 & $7.45\times10^{-14}$\\
			320 & $9.09781\times10^{-8}$ & $5.05908\times10^{-8}$ & 2.0000 & $1.40\times10^{-13}$\\
			\bottomrule
		\end{tabular}
		\caption{Unconstrained P1 finite-element convergence and exact discrete global conservation for the pure natural Neumann two-channel benchmark on $H^1(0,1;\mathbb R^2)$.}
		\label{tab:nonsepneumann}
	\end{table}
	
	These independent collocation and finite-element checks confirm the projection identity, $H^1$ coercivity, and natural boundary behavior of the coupled operator on this synthetic benchmark.
	
	\FloatBarrier
	\section{Discussion and conclusions}
	\label{sec:discussion}
	
	\subsection{Overview of the geometric chain and incremental regimes}
	
	The geometric construction proceeds through four linked steps. First, Theorem~\ref{thm:ambient-pseudoriemannian} shows that lifting a degenerate extended Hessian directly to a nondegenerate ambient contact metric $G_{\rm new}^{\rm loc}$ reproduces the type-I Quevedo pullback on $\cL_\Phi$ but forces indefinite split signature $(N+1,N)$. Second, Theorem~\ref{thm:scale-reduction} removes the radial scaling orbit of a degree-one homogeneous potential via a potential-adapted strict contact shear and zero-momentum reduction on $r>0$, turning each fixed-scale slice $\Sigma_c$ into an $(N-1)$-dimensional Legendrian submanifold $\overline\cL_\Phi$ of the reduced contact space $\overline{\cM}$. Third, whenever the restricted section metric $\overline g_c$ is positive definite, Theorem~\ref{thm:vertical-duality} yields a unique $\overline\omega$-compatible completion $(\overline h_c,J_{A_c})$ adapted to the vertical Darboux polarization $\overline{\mathcal V}$, placing the exact inverse $A_c^{-1}$ on $\overline{\mathcal V}$. Fourth, Sec.~\ref{sec:covector} recasts any closed-range covector-driven quadratic action on $\overline\cL_\Phi$ as an orthogonal-projection problem.
	
	Connecting this geometric chain to continuum transport produces two complementary incremental variational regimes, summarized in Table~\ref{tab:regime_comparison}.
	
	\begin{table}[ht]
		\centering
		\footnotesize
		\renewcommand{\arraystretch}{1.22}
		\begin{tabular}{@{}>{\raggedright\arraybackslash}p{0.21\linewidth}>{\raggedright\arraybackslash}p{0.24\linewidth}>{\raggedright\arraybackslash}p{0.24\linewidth}>{\raggedright\arraybackslash}p{0.25\linewidth}@{}}
			\toprule
			Regime \& functional & Metric \& coupling structure & Domain, BCs \& conservation & Duality, entropy \& verification \\
			\midrule
			Frozen vertical M\&S / Schur extension ($\mathcal T_C[u]$, Eqs.~\eqref{eq:TMS}, \eqref{eq:nonsepFunctional}) &
			Frozen $A_c>0$ ($C=0$ or $C\ne0$ with $\mathsf S>0$); $D=(\Delta t L)^{-1}\otimes I_d$ absorbs $\Delta t$; weighted $c(x)=\lambda\chi_E(x)$ allowed. &
			Any closed $\mathscr U\subseteq H^1(\Omega_x;\mathbb R^m)$ (Dirichlet, mixed, natural Neumann); exact $\int p_E\,\dd V=0$ on $H^1$. &
			Exact $A_c$-orthogonal projection (Prop.~\ref{prop:projMS}); $O(M^{-2})$ P1 convergence and collocation match (Sec.~\ref{sec:nonsep}); multi-step entropy open for $C\ne0$. \\
			\addlinespace[4pt]
			Nonlinear Bregman scheme ($\mathcal F_k[u]$, Eq.~\eqref{eq:nl-functional}) &
			Separable ($C=0$), uniformly convex $\Phi_{\rm eq}$, uniformly elliptic $L_k$; second-order tangent limit recovers $\mathcal T[u]$. &
			Bounded connected Lipschitz $\Omega_x$ with natural no-flux BC; exact conservation $\int e_{k+1}\,\dd V=\int e_k\,\dd V$. &
			Discrete entropy inequality~\eqref{eq:nl-entropy-ineq} and geometric convergence to homogeneous $e_{\rm eq}$ (Thm.~\ref{thm:nonlinear-entropy}); FV validation on $N\in\{40,80,160,320\}$ (Sec.~\ref{sec:C0_numerical_validation}). \\
			\bottomrule
		\end{tabular}
		\caption{Comparison of the two incremental variational regimes developed from the scale-reduced Hessian geometry.}
		\label{tab:regime_comparison}
	\end{table}
	
	\subsection{Future research directions}
	
	\paragraph{Material-specific potentials and constitutive mixed Hessians.}
	A natural next step is to construct an extended fundamental relation for a specific medium (for example, a model with internal relaxation variables, flux-memory coordinates, or thermoelastic--diffusive coupling) within a single affine thermodynamic chart. Evaluating its reduced blocks in a common Darboux normalization allows one to determine $C_H^{\rm red}=\mathsf R_\Sigma^T H_{E\psi}$ constitutively (as a mixed second derivative of the potential, distinct from the Onsager cross coefficient $L_{12}$), check local Hessian integrability, and test positivity of the full Schur complement $T_H^{\rm red}-C_H^{\rm red}D_H^{-1}(C_H^{\rm red})^T$. In terms of candidate materials, the two coupling mechanisms point to distinct physical testbeds: calibrated centrosymmetric thermoelectrics provide natural benchmarks for the separable nonlinear regime with nonzero Onsager cross-coupling ($L_{12}\ne0$, $C_H^{\rm red}=0$), whereas a physically nonzero mixed Hessian $C_H^{\rm red}\ne0$ requires non-centrosymmetric or spatially parity-breaking media---such as polar pyroelectric, ferroelectric, or piezoelectric crystals in which cumulative charge displacement (polarization) couples directly to thermal or mechanical state variables in the free energy, or structurally graded heterostructures.
	
	\paragraph{Entropy-compatible incremental dynamics for coupled and boundary-driven systems.}
	Theorem~\ref{thm:nonlinear-entropy} establishes a discrete entropy-production inequality for the closed, no-flux separable ($C=0$) regime under uniform convexity. Extending this guarantee to boundary-driven systems and to nonseparable mixed-Hessian couplings ($C\ne0$) requires establishing a discrete inequality of the form
	\[
	\Delta S_{\rm system}+\Delta S_{\rm boundary}
	\geq \Delta t\int_{\Omega_x} X^T L_sX\,\dd V\geq0,
	\]
	where $\Delta S_{\rm boundary}$ accounts for the outward boundary entropy flux, $X$ denotes the discrete state-dependent thermodynamic forces, and $L_s\succeq0$ is assumed independently of Onsager symmetry. Identifying nonlinear Bregman-type extensions and boundary conditions that enforce this inequality when $C\ne0$ or when boundary fluxes are active remains open.
	
	\paragraph{Section selection and partial-Legendre covariance.}
	Because the reduced metric and compatible completion depend on the chosen scale section and vertical polarization, it remains open whether physically equivalent scale sections admit isometric reductions or a natural constitutive selection criterion. A related geometric question is how far local partial-Legendre covariance can be extended while respecting the fixed-pair strata where polarization-independent contact metrics are obstructed \cite{LopezMonsalvo2021}.
	
	\paragraph{Fully coupled material-level validation.}
	Extending the synthetic benchmarks of Secs.~\ref{sec:C0_numerical_validation} and~\ref{sec:nonsep} to a calibrated physical medium will require combining a sample-specific extended potential, experimentally grounded transport coefficients and boundary conditions, and a sequential nonlinear time-stepping solver, verifying spatial and temporal convergence alongside energy conservation, reciprocity, and discrete entropy production within the same simulation.
	
	\subsection{Concluding remarks}
	
	This paper establishes a local geometric--variational correspondence between scale-reduced thermodynamic Hessian geometry, compatible vertical metric duality, and incremental transport functionals. Through the compatible complex structure $J_{A_c}$ and the inverse-Hessian process map $\mathcal K_A=A_c^{-1}\mathcal B$, Proposition~\ref{prop:projMS} recasts both the separable M\&S Tisza--Onsager functional and its Schur-coupled nonseparable extension as orthogonal-projection problems on closed subspaces of $H^1$, confirmed numerically by independent collocation and P1 finite-element solutions under homogeneous Dirichlet and pure natural Neumann boundary conditions. In the separable ($C=0$) no-flux regime, Theorem~\ref{thm:nonlinear-entropy} further embeds the frozen-Hessian functional as the quadratic tangent approximation of a Bregman-extended nonlinear scheme with exact conservation, discrete entropy production, and geometric convergence to homogeneous equilibrium, verified on a one-dimensional cell-centred finite-volume benchmark.
	
	Because the compatible completion and projection theorems rely only on symmetry and positive definiteness of the reduced metric under the stated regularity and fixed-section hypotheses, they apply beyond the specific type-I Quevedo conformal representative to any positive-definite reduced Hessian geometry. Constitutive identification of the mixed Hessian block for real media, verification of complete Hessian positivity on experimental equations of state, and discrete entropy inequalities for boundary-driven and nonseparable ($C\ne0$) coupled evolutions remain the central physical problems for future work.
	
	\paragraph*{Data and code availability.}
	The Python scripts \texttt{C0\_nonlinear\_fv\_benchmark.py} (reproducing the nonlinear separable finite-volume tables, diagnostics, and figures of Sec.~\ref{sec:C0_numerical_validation}) and \texttt{rebuild\_benchmark.py} (reproducing the collocation reference solutions, P1 finite-element convergence tables, continuous-space orthogonality diagnostics, and figures for the Dirichlet and pure natural Neumann benchmarks of Sec.~\ref{sec:nonsep} via \texttt{-{}-with-neumann}), together with the symbolic and algebraic verification scripts for Secs.~\ref{sec:completion}--\ref{sec:idealgas}, are provided in the ancillary/supplementary files accompanying this manuscript.

\end{document}